%% file: main.tex
\documentclass[%
 amsmath,amssymb,
 aps,
prd,
twocolumn,
superscriptaddress
]{revtex4-2}

\usepackage{graphicx}
\usepackage{dcolumn}
\usepackage{bm}
\usepackage{mathtools}
\usepackage{hyperref}
\usepackage{xcolor}
\usepackage{tikz}
\usepackage{enumitem}
\usepackage{booktabs}

\usetikzlibrary{arrows.meta,positioning}

\allowdisplaybreaks
\newcommand{\nn}{\nonumber}
\newcommand{\dd}{\text{d}}
\newcommand{\CF}[1]{\mathcal{C}_{\mathcal{F},#1}}
\newcommand{\CP}{\mathcal{C}_{P}}
\newcommand{\Cl}{\mathcal{C}_\lambda}
\newcommand{\Crms}{\mathcal{C}_\text{rms}}
\newcommand{\Brms}{B_\text{rms}}
\newcommand{\lI}{\lambda_\text{I}}

\begin{document}

\preprint{XXX}


\title{On the Parametrization of Turbulent Power-Law Spectra for Divergence-Free Homogeneous and Isotropic Vector Fields}

\author{Andrey Saveliev}
\email{anvsavelev@kantiana.ru}
\affiliation{Immanuel Kant Baltic Federal University, Institute of Mathematics and Information Technology \\
Ul.~A.~Nevskogo 14, 236016 Kaliningrad, Russia\\}
\affiliation{Sofia Kovalevskaya North-West Center for Mathematical Research \\
Ul.~A.~Nevskogo 14, 236016 Kaliningrad, Russia\\}
\affiliation{
Lomonosov Moscow State University,
Faculty of Computational Mathematics and Cybernetics \\
GSP-1, Leninskiye Gory 1-52, 119991 Moscow, Russia}

\author{Rafael \surname{Alves Batista}}%
\email{ralvesbatista@ifsc.usp.br}
\affiliation{Universidade de São Paulo, 
Instituto de Física de São Carlos \\ 
CP 369, 13560-970, São Carlos-SP, Brazil}
\affiliation{Sorbonne Universit\'e,
Institut d’Astrophysique de Paris (IAP)\\
98 bis boulevard Arago, 75014 Paris, France\\}

\affiliation{Laboratoire de Physique Nucl\'eaire et de Hautes Energies (LPNHE) \\ 
4 Place Jussieu, 75005 Paris, France}

\author{Feodor Mishin}
\email{fm2854@columbia.edu}
\affiliation{Columbia University,Department of Mathematics\\
2990 Broadway, New York, NY 10027, USA}


\date{\today}

\begin{abstract}
Homogeneous and isotropic turbulence has been studied for almost a century in contexts ranging from plasma physics and fluid dynamics to astrophysics and cosmology. This diversity of approaches has helped advance both the theory and its tools, but it also creates a practical problem: each community brings the formalisms and conventions of its own field, which can make direct comparison difficult. For instance, conventions often differ by a given factor, and spectral indices are defined inconsistently. Here we aim to provide a dictionary of sorts that unifies the various conventions found in the literature for stochastic power-law spectra of divergence-free, homogeneous, and isotropic vector fields. We then map these conventions onto a small set of parameters whose combinations uniquely identify each convention, and single out the combination of these parameters that relates the spectrum to the root-mean-square value of the field. Building on this formalism, we also propose a general parametrization of power-law spectra, which may help standardize studies of turbulence and ensure consistency across different analyses. Our results apply to, among others, stochastic magnetic fields and incompressible velocity fields, and provide a consistent basis for setting up and comparing numerical simulations.
\end{abstract}

\maketitle


\section{Introduction}

The theoretical foundations of turbulence were laid almost one hundred years ago by pioneers such as Taylor~\cite{Taylor1935,Taylor1939}, Loytsyanskiy~\cite{Loytsyanskiy1939,NACA.TM.1079}, Kolmogorov~\cite{1941DoSSR..30..301K,ProcUSSRAcadSci.32.19}, and Batchelor~\cite{Batchelor1946,Batchelor1947,BatchelorTownsend1948}. Because turbulence appears in many areas of science and technology, the same mathematical objects, such as the two-point correlation tensor, Fourier transforms, spectral indices of power laws, and integral scales, have been used in various disciplines, including fluid dynamics, plasma physics, thermodynamics, oceanography, meteorology, astrophysics, and cosmology \cite{Gibson:1996pzi,Alberti2023}. Each of these fields has its own specific goals and motivations, which has led to the development of different conventions and formalisms.

These differences in convention are not merely cosmetic. A Kolmogorov spectrum, for example, can be found  in the literature with the spectral indices $-11/3$ \cite{Gibson:1991kke}, $-5/3$ \cite{Beresnyak:2010xm}, $+2/3$ \cite{birnir2013kolmogorov}, $+5/3$ \cite{barenghi2016regimes}, $+11/6$ \cite{1970JOSA...60..248Y} and $+11/3$ \cite{toselli2008free}, depending on how exactly it is defined (e.g., through the spectral density, the logarithmic spectrum, dimensionality, etc.) and on the sign convention for the spectral index, while its amplitude also depends on the normalization of the Fourier transform. The same is true for the notions of \emph{coherence length}, \emph{correlation length}, and \emph{integral scale}, which can be defined in different ways, as discussed in Sec.~\ref{sec:CorrLen}. Anyone who compares two papers, or who sets up a simulation to reproduce a published result, must therefore first work out which conventions each paper uses, and this is not always possible from the text alone.

In this work, we address this problem for divergence-free, homogeneous, and isotropic vector fields with power-law spectra. Since magnetic fields are divergence-free by nature, we henceforth denote the field by $\mathbf{B}$; nevertheless, all results apply equally to other divergence-free fields, such as incompressible velocity fields. To the best of our knowledge, a systematic and quantitative cross-check of these conventions has so far been performed only in part \cite{durrer2013a,Vachaspati:2020blt, shukurov2021astrophysical}. 

This work is structured as follows: in Sec.~\ref{sec:SpectrumDiscussion} we reduce the conventions for the Fourier transform, the normalization of the spectrum, the spectral index, and the integral scale to a small set of constants, and find a combination of these parameters ($\Crms$) that directly relates the spectrum to the root-mean-square value of the field ($\Brms$). Then, in Sec.~\ref{sec:PowerLawParam}, we construct, in closed form, broken power-law spectra with prescribed values of $\Brms$ and of the integral scale ($\lI$). We use these results to show how the integral scale of a power-law spectrum depends on its dynamic range, i.e.~on the numerical resolution, and why it generally differs from the peak scale of the spectrum (Secs.~\ref{sec:singleS} and \ref{sec:continuousS}). Finally, in Sec.~\ref{sec:Conclusions}, we summarize our recommendations for reporting conventions.

\section{The Basic Concepts and Parameters of the Turbulent Spectrum} \label{sec:SpectrumDiscussion}

In this section, we discuss the basic concepts required to describe a turbulent spectrum: the relation between the correlation function and the spectrum, the spectral index of a power-law spectrum, and the main characteristic length scales. 

\begin{figure}[ht!]
    \centering
    \input{figures/overview.tex}
    \caption{The chain of definitions from a field $\mathbf{B}(\mathbf{x})$ to the quantities usually quoted, with the convention parameters at each step. Only the combination $\Crms$ of $\CP$ and $\CF{1}$ enters the relation between the spectrum and $\Brms$ [Eq.~(\ref{BrmsGen})]; $\CF{1}$ matters separately only when Fourier amplitudes themselves are generated, as in the initial conditions of a simulation.}
    \label{fig:overview}
\end{figure}
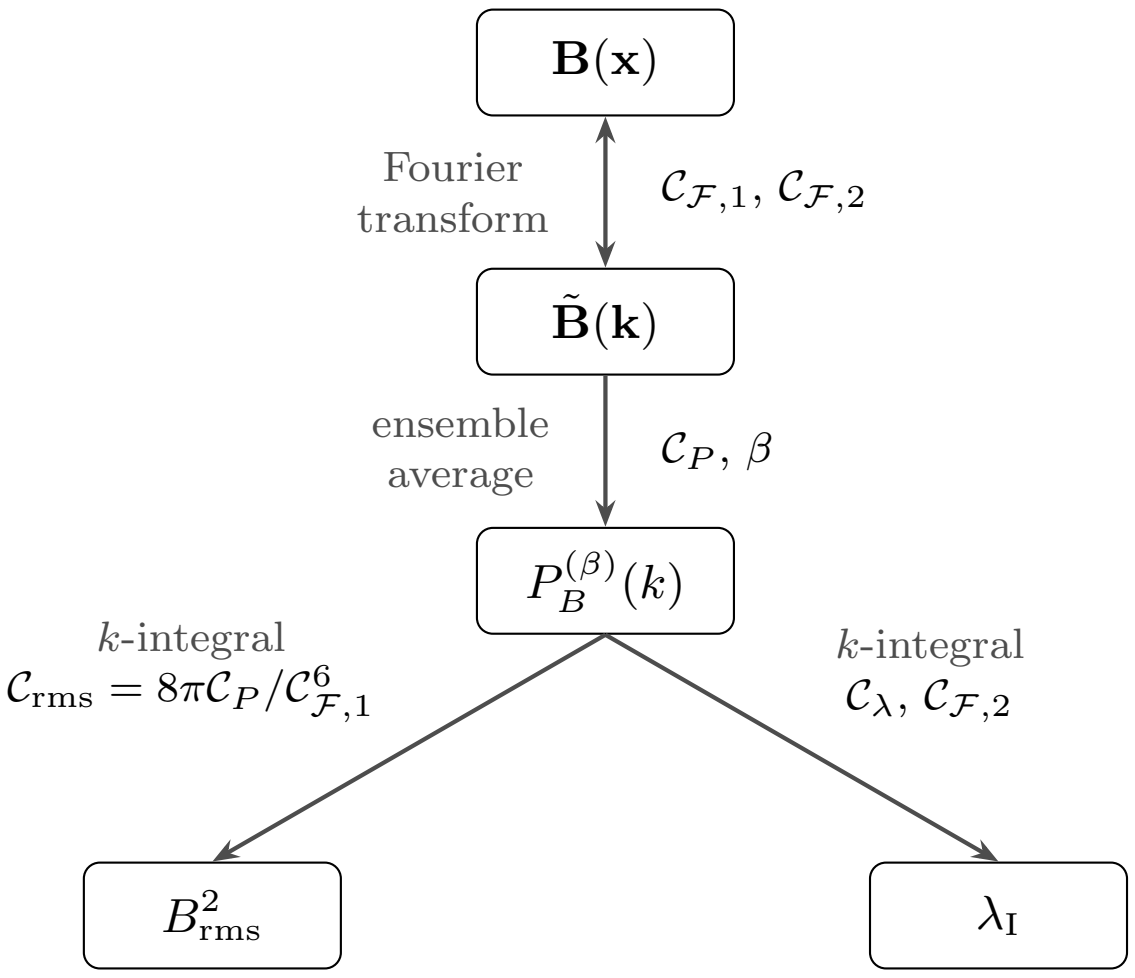

Throughout this work, we revisit the various definitions that lead from a field $\mathbf{B}(\mathbf{x})$ to the quantities that are usually quoted in the literature, as well as the constants that enter at each step. To prepare for this discussion, we summarize this chain of definitions in Fig.~\ref{fig:overview}.

\subsection{The Correlation Function and the Spectrum} \label{sec:CorrFuncSpectrum}

The correlation function $\zeta$ between the $i$th and $j$th component of the field $\mathbf{B}$ at positions $\mathbf{x}_{0}$ and $\mathbf{x}_{0} + \mathbf{x}$, respectively, is defined as
\begin{equation} \label{CorrFuncDefGen}
\zeta_{ij}(\mathbf{x}) \equiv \left< B_{i}(\mathbf{x}_{0}) B_{j}^{*}(\mathbf{x}_{0} + \mathbf{x}) \right>\,,
\end{equation}
where the brackets denote an ensemble average. Homogeneity guarantees that $\zeta_{ij}$ depends only on the separation $\mathbf{x}$, and not on $\mathbf{x}_{0}$. The same information is contained in Fourier space, where homogeneity makes different wave modes uncorrelated: the spectrum is proportional to the Fourier transform of the correlation function (the Wiener-Khinchin theorem~\cite{wiener1930generalized,khintchine1934korrelationstheorie}). For a homogeneous, isotropic, divergence-free, and non-helical vector field the power spectrum $P_{B}^{(\beta)}(k)$ is defined through the relation
\begin{equation} \label{PBdefGen}
\left< \tilde{B}_{i}(\mathbf{k}) \tilde{B}_{j}^{*}(\mathbf{k}') \right> = \CP \left( \delta_{ij} - \hat{k}_{i} \hat{k}_{j} \right) \frac{P_{B}^{(\beta)}(k)}{k^{\beta}} \delta(\mathbf{k} - \mathbf{k}')\,,
\end{equation}
where $\tilde{B}_{i}(\mathbf{k})$ is the Fourier transform of the $i$th component of the vector field $\mathbf{B}$ for the wave vector $\mathbf{k}$, $\CP$ is the convention parameter for the normalization of the spectrum, and the exponent $\beta$ (discussed below) fixes which function is regarded as ``the spectrum''. The projector $\delta_{ij} - \hat{k}_{i}\hat{k}_{j}$ removes the component along $\mathbf{k}$, as required by $\nabla \cdot \mathbf{B} = 0$. In the case of helical fields, they would require an additional antisymmetric term, proportional to $\epsilon_{ijl}\hat{k}_{l}$~\cite{durrer2013a}.

At this point, we introduce two more convention parameters, $\mathcal{C}_{{\rm \mathcal{F}},1}$ and $\mathcal{C}_{{\rm \mathcal{F}},2}$, which fix the convention for the (inverse) Fourier transform,
\begin{equation}
B_{i}(\mathbf{x}) = \frac{1}{\mathcal{C}_{{\rm \mathcal{F}},1}^{3}} \int \tilde{B}_{i}(\mathbf{k}) e^{i \mathcal{C}_{{\rm \mathcal{F}},2} \mathbf{k}\cdot\mathbf{x}}\, {\rm d}^{3}k\,.
\end{equation}
Here, $\mathcal{C}_{{\rm \mathcal{F}},2}$ sets the correspondence between a length scale $L$ and a wavenumber $k$, namely $\mathcal{C}_{{\rm \mathcal{F}},2}=2\pi$ for $k=1/L$ and $\mathcal{C}_{{\rm \mathcal{F}},2}=1$ for $k=2\pi/L$. For the former case, we have $\mathcal{C}_{{\rm \mathcal{F}},1}=1$, while for the latter one can choose $\mathcal{C}_{{\rm \mathcal{F}},1} = \sqrt{2\pi}$ or $\mathcal{C}_{{\rm \mathcal{F}},1}= 2\pi$, for a unitary or a non-unitary Fourier transform, respectively.

Using this, we can write
\begin{align} \label{CorrFuncGen}
&\zeta_{ij}(\mathbf{x}) \equiv \left< B_{i}(\mathbf{x}_{0}) B_{j}^{*}(\mathbf{x}_{0} + \mathbf{x}) \right> = \frac{1}{\mathcal{C}_{{\rm \mathcal{F}},1}^{6}} \nn\\
&\times\left< \int \tilde{B}_{i}(\mathbf{k}) e^{i \mathcal{C}_{{\rm \mathcal{F}},2} \mathbf{k}\cdot\mathbf{x}_{0}}\, {\rm d}^{3}k \int \tilde{B}^{*}_{j}(\mathbf{k}') e^{-i \mathcal{C}_{{\rm \mathcal{F}},2}\mathbf{k}'\cdot(\mathbf{x}_{0}+\mathbf{x})}\, {\rm d}^{3}k' \right> \nn\\
&= \frac{1}{\mathcal{C}_{{\rm \mathcal{F}},1}^{6}} \iint \left<\tilde{B}_{i}(\mathbf{k}) \tilde{B}^{*}_{j}(\mathbf{k}')\right> e^{\mathcal{C}_{{\rm \mathcal{F}},2}[i \mathbf{k}\cdot\mathbf{x}_{0}-i \mathbf{k}'\cdot(\mathbf{x}+\mathbf{x}_{0})]}\, {\rm d}^{3}k {\rm d}^{3}k' \nn\\
&\stackrel{(\ref{PBdefGen})}{=} \frac{\CP}{\mathcal{C}_{{\rm \mathcal{F}},1}^{6}} \int \left( \delta_{ij} - \frac{k_{i}k_{j}}{k^{2}} \right) \frac{P_{B}^{(\beta)}(k)}{k^{\beta}} e^{-i \mathcal{C}_{{\rm \mathcal{F}},2} \mathbf{k} \cdot \mathbf{x}} \, {\rm d}^{3}k\,, 
\end{align}
from which the normalization of $P_{B}^{(\beta)}(k)$ follows:
\begin{align} \label{BrmsGen}
&\Brms^{2} = \left< B_{i}(\mathbf{x}) B_{i}(\mathbf{x}) \right> \equiv \zeta_{ii}(0) \stackrel{(\ref{CorrFuncGen})}{=} \frac{2 \CP}{\mathcal{C}_{{\rm \mathcal{F}},1}^{6}} \int \frac{P_{B}^{(\beta)}(k)}{k^{\beta}} \, {\rm d}^{3}k \nn\\
&= \frac{8\pi \CP}{\mathcal{C}_{{\rm \mathcal{F}},1}^{6}} \int k^{2-\beta} P_{B}^{(\beta)}(k) \, {\rm d}k \nn\\
&= \Crms \int k^{2-\beta} P_{B}^{(\beta)}(k) \, {\rm d}k\,,
\end{align}
where we introduced the convention parameter
\begin{equation}
\Crms \equiv \frac{8\pi \CP}{\mathcal{C}_{{\rm \mathcal{F}},1}^{6}}\,.
\end{equation}
Note that the factor of $2$ in Eq.~(\ref{BrmsGen}) is the trace of the projector, $\Sigma_{i} (\delta_{ii} - \hat{k}_{i}\hat{k}_{i}) = 2$: it simply counts the two components of $\tilde{\mathbf{B}}$ perpendicular to $\mathbf{k}$.

As one can see, the relation between the statistical treatment of turbulence -- represented by the correlation function -- and the physical quantity, i.e.~the root-mean-square value of the quantity considered, contains one free parameter, $\CP$, which, in principle, may be chosen freely. On the other hand, $\mathcal{C}_{{\rm \mathcal{F}},1}$ is fixed by the convention chosen for the Fourier transform, so that, before carrying out any calculation with this expression, one has to make sure that matching definitions are used.

\begin{table}
    \centering
    \caption{Values of $\CP$ for different Fourier and spectral
    normalization conventions, according to relations
    (\ref{SpectrumBsq})--(\ref{SpectrumBEcgi}).}
    \label{tab:Cnorm}

    \renewcommand{\arraystretch}{1.4}
    \setlength{\arrayrulewidth}{0.2pt}
    \setlength{\tabcolsep}{2pt}

    \begin{tabular}{c|cc|cc|cc}
        \toprule
        & \multicolumn{2}{c|}{$\mathcal{C}_{\mathcal{F},1} = 1$}
        & \multicolumn{2}{c|}{$\mathcal{C}_{\mathcal{F},1} = \sqrt{2\pi}$}
        & \multicolumn{2}{c}{$\mathcal{C}_{\mathcal{F},1} = 2\pi$} \\
        \cmidrule(lr){2-3}
        \cmidrule(lr){4-5}
        \cmidrule(lr){6-7}
        normalization
        & $P_B$ & $E_B, S_B$
        & $P_B$ & $E_B, S_B$
        & $P_B$ & $E_B, S_B$ \\
        \midrule
        $\Brms^{2}$
        & $\frac{1}{2}$ & $\frac{1}{8\pi}$
        & $4\pi^{3}$ & $\pi^{2}$
        & $32\pi^{6}$ & $8\pi^{5}$ \\
        \hline

        $\frac{\Brms^{2}}{2\mu_{0}}$
        & $\mu_{0}$ & $\frac{\mu_{0}}{4\pi}$
        & $8\pi^{3}\mu_{0}$ & $2\pi^{2}\mu_{0}$
        & $64\pi^{6}\mu_{0}$ & $16\pi^{5}\mu_{0}$ \\
        \hline

        $\frac{\Brms^{2}}{8\pi}$
        & $4\pi$ & $1$
        & $32\pi^{4}$ & $8\pi^{3}$
        & $256\pi^{7}$ & $64\pi^{6}$ \\
        \bottomrule
    \end{tabular}
\end{table}

A major source of confusion between different publications is the choice of the function that is called ``the spectrum''. There are mainly three natural choices (each represented by a specific value of $\beta$), one of which, $P_{B}\equiv P_{B}^{(0)}$ (i.e.~$\beta = 0$), is used predominantly in this work. The motivation for this definition can be seen directly from Eq.~(\ref{PBdefGen}), since one then has the simple relation
\begin{equation}
\left< \tilde{B}_{i}(\mathbf{k}) \tilde{B}_{j}^{*}(\mathbf{k}') \right> \propto P_{B}(k)\,,
\end{equation}
such that this definition was probably motivated by the wish for a simple form of the correlation function in Fourier space.

On the other hand, all three spectrum definitions can also be motivated by relation (\ref{BrmsGen}), depending on which kind of integration one wants to emphasize, namely
\begin{align} \label{SpectrumBInt}
&\Brms^{2} \propto \int P_{B}(k) \, {\rm d}^{3}k \propto \int E_{B}(k) \, {\rm d}k \propto \int S_{B}(k) \, {\rm d}\ln k\,,
\end{align}
which corresponds to the relations
\begin{equation} \label{SpectrumB}
E_{B}(k) \propto k^{2} P_{B}(k)\,,\, S_{B}(k) \propto k^{3} P_{B}(k)\,.
\end{equation}

Here, $E_{B}(k)\,\dd k$ can be interpreted as the contribution to $\Brms^{2}$ of a spherical shell of radius $k$ and thickness $\dd k$ in Fourier space, whereas $S_{B}(k)$ is the contribution per logarithmic interval of wavenumber; a flat $S_{B}$, for instance, means that every decade in $k$ holds the same energy.

In order to fix the value of $\CP$, there are two main approaches. On the one hand, one can demand that the proportionalities in (\ref{SpectrumBInt}) become equalities, i.e.
\begin{align} \label{SpectrumBsq}
&\Brms^{2} = \int P_{B}(k) \, {\rm d}^{3}k = \int E_{B}(k) \, {\rm d}k = \int S_{B}(k) \, {\rm d}\ln k\,.
\end{align}
On the other hand, one can do the same for the magnetic energy density and demand
\begin{align} \label{SpectrumBESI}
&\frac{\Brms^{2}}{2\mu_{0}} = \int P_{B}(k) \, {\rm d}^{3}k = \int E_{B}(k) \, {\rm d}k = \int S_{B}(k) \, {\rm d}\ln k
\end{align}
or
\begin{align} \label{SpectrumBEcgi}
&\frac{\Brms^{2}}{8\pi} = \int P_{B}(k) \, {\rm d}^{3}k = \int E_{B}(k) \, {\rm d}k = \int S_{B}(k) \, {\rm d}\ln k
\end{align}
for SI and cgs units, respectively.

The resulting values of $\CP$ for the different cases are summarized in Tab.~\ref{tab:Cnorm}.

\subsection{The Spectral Index} \label{sec:SpecIndex}

Since the turbulent spectrum is usually assumed to follow a power law (in the inertial range, far from the scales at which energy is injected and dissipated, there is no characteristic scale, and a power law is the only form without one) \cite{zakharov1967weak}, we define the spectral index $n^{(\beta)}$ through
\begin{equation}
P_{B}^{(\beta)} \propto k^{n^{(\beta)}}\,,
\end{equation}
and, in particular for the three choices of $\beta$ discussed above,
\begin{equation}
P_{B}(k) \propto k^{n}\,,\,E_{B}(k) \propto k^{\alpha} \,,\, S_{B}(k) \propto k^{p}
\end{equation}
with
\begin{equation}
n\equiv n^{(0)}\,,\,\alpha \equiv n^{(2)} \,,\, p \equiv n^{(3)}\,.
\end{equation}
For a fixed $\CP$, Eq.~(\ref{PBdefGen}) implies $P_{B}^{(\beta)}(k) = k^{\beta} P_{B}(k)$, i.e.~$n^{(\beta)} = n + \beta$, and the equalities (\ref{SpectrumBsq})--(\ref{SpectrumBEcgi}) may also be written as
\begin{equation}
E_{B}(k) = 4\pi P_{B}^{(2)}(k) \,, S_{B}(k) = 4\pi P_{B}^{(3)}(k)\,.
\end{equation}

There are two more variations in the definition of the spectral index. On the one hand, one can reverse its sign, i.e.
\begin{equation}
n^{(\beta)*} \equiv -n^{(\beta)}\,,
\end{equation}
such that for the cases described above we get
\begin{equation}
n^{*} \equiv -n\,,\, \alpha^{*} \equiv -\alpha\,,\, p^{*} \equiv -p\,.
\end{equation}
On the other hand, one can also consider the field amplitude, rather than its square, as the basic spectral quantity, and therefore define
\begin{equation}
\tilde{n}^{(\beta)} \equiv \frac{n^{(\beta)}}{2}\,,
\end{equation}
such that for the cases described above we get
\begin{equation}
\tilde{n} \equiv \frac{n}{2}\,,\, \tilde{\alpha} \equiv \frac{\alpha}{2}\,,\, \tilde{p} \equiv \frac{p}{2}\,.
\end{equation}
In the field of large-scale cosmic magnetic fields alone, at least five of these conventions have been used in some of the most significant works and reviews, namely $n$ \cite{Grasso:2000wj,Durrer:2003ja,kulsrud2008a,neronov2009a,Kandus:2010nw,Planck:2015zrl,Subramanian:2015lua}, $\alpha$ \cite{kronberg1994a,Giovannini:2003yn,Brandenburg:2004jv,Kahniashvili:2009mf,2012SSRv..166...97A}, $p$ \cite{banerjee2004a,Tashiro:2012mf,jedamzik2019a,Vachaspati:2020blt,Batista:2021rgm}, $n^{*}$ \cite{durrer2013a}, and $\alpha^{*}$ \cite{Casse:2001be,Harari:2002dy,Rogachevskii:2017uyc}, while the remaining conventions are used rather rarely, for example, in Refs.~\cite{sigl1997a,Xiao:2026ixz}.

Apart from the different values of the spectral index that describe the same spectrum, the names of the corresponding spectra also vary. In general, there are two naming conventions: after the corresponding ``color'', and after the author(s) who first described the specific spectrum. Both are presented in Tab.~\ref{tab:SpecIndNaming}.

\begin{table*}
    \centering
    \renewcommand{\arraystretch}{1.25}
    \setlength{\tabcolsep}{3pt}
    \setlength{\arrayrulewidth}{0.1pt}
    \small

    \caption{Naming conventions for theoretically predicted spectra
    with specific spectral indices, both in general terms (named
    after a color) and specifically for turbulence (named after an
    author). For each convention, the exact value and its decimal
    approximation are given. See main text for a discussion of earlier
    or alternative definitions. Note that some of these spectra were
    derived for two-dimensional systems (e.g., those of
    Refs.~\cite{Saffman1971,1967PhFl...10.1417K}, for two-dimensional
    turbulence, and of Refs.~\cite{ZakharovFilonenko1966,zakharov1967weak},
    for surface waves); for these, the conversion between the columns,
    which assumes three dimensions, is only formal.}

    \begin{tabular}{@{}l | cc | cc | cc | l@{}}
        \toprule
        name
        & \multicolumn{2}{|c}{$n=-n^{*}=2\tilde{n}=n^{(0)}$}
        & \multicolumn{2}{|c}{$\alpha=-\alpha^{*}=2\tilde{\alpha}=n^{(2)}$}
        & \multicolumn{2}{|c|}{$p=-p^{*}=2\tilde{p}=n^{(3)}$}
        & reference \\
        \midrule
        \addlinespace[3pt]

        Heisenberg
        & $-9$ & $-9.00$
        & $-7$ & $-7.00$
        & $-6$ & $-6.00$
        & \cite{Heisenberg1948a,10.1098/rspa.1948.0127} \\
        \hline

        Batchelor--Howells--Townsend
        & $-23/3$ & $-7.67$
        & $-17/3$ & $-5.67$
        & $-14/3$ & $-4.67$
        & \cite{1959JFM.....5..134B} \\
        \hline

        Saffman
        & $-6$ & $-6.00$
        & $-4$ & $-4.00$
        & $-3$ & $-3.00$
        & \cite{Saffman1971,2004JETPL..80...83K} \\
        \hline

        Kraichnan
        & $-5$ & $-5.00$
        & $-3$ & $-3.00$
        & $-2$ & $-2.00$
        & \cite{1967PhFl...10.1417K,1971JFM....47..525K} \\
        \hline

        Zakharov--Filonenko
        & $-19/4$ & $-4.75$
        & $-11/4$ & $-2.75$
        & $-7/4$ & $-1.75$
        & \cite{ZakharovFilonenko1966,zakharov1967weak,pushkarev1996turbulence} \\
        \hline

        Langmuir
        & $-9/2$ & $-4.50$
        & $-5/2$ & $-2.50$
        & $-3/2$ & $-1.50$
        & \cite{Liperovskiy1970} \\
        \hline

        Bolgiano--Obukhov
        & $-21/5$ & $-4.20$
        & $-11/5$ & $-2.20$
        & $-6/5$ & $-1.20$
        & \cite{1959JGR....64.2226B,Obukhov1959.DAN} \\
        \hline

        shock-dominated/Burgers/Langmuir
        & $-4$ & $-4.00$
        & $-2$ & $-2.00$
        & $-1$ & $-1.00$
        & \cite{Burgers.1950.1,Burgers.1950.2,Burgers.1950.3,PhysRevLett.31.1482,Khakimov1975,2004JETPL..80...83K} \\
        \hline

        She--Leveque
        & $-\frac{47}{9}+2\left(\frac{2}{3}\right)^{\frac{2}{3}}$
        & $-3.70$
        & $-\frac{29}{9}+2\left(\frac{2}{3}\right)^{\frac{2}{3}}$
        & $-1.70$
        & $-\frac{20}{9}+2\left(\frac{2}{3}\right)^{\frac{2}{3}}$
        & $-0.70$
        & \cite{She:1994zz} \\
        \hline

        Kolmogorov
        & $-11/3$ & $-3.67$
        & $-5/3$ & $-1.67$
        & $-2/3$ & $-0.67$
        & \cite{1941DoSSR..30..301K,1991RSPSA.434....9K} \\
        \hline

        Iroshnikov--Kraichnan
        & $-7/2$ & $-3.50$
        & $-3/2$ & $-1.50$
        & $-1/2$ & $-0.50$
        & \cite{1964SvA.....7..566I,1965PhFl....8.1385K} \\
        \hline

        purple/scale-invariant/Batchelor
        & $-3$ & $-3.00$
        & $-1$ & $-1.00$
        & $0$ & $+0.00$
        & \cite{1959JFM.....5..113B,1994PhFl....6.1820H} \\
        \hline

        red/Brownian
        & $-2$ & $-2.00$
        & $0$ & $+0.00$
        & $1$ & $+1.00$
        & \cite{doyle2018colour,ghasemi2022different} \\
        \hline

        pink
        & $-1$ & $-1.00$
        & $1$ & $+1.00$
        & $2$ & $+2.00$
        & \cite{Holmes1960,doyle2018colour,ghasemi2022different} \\
        \hline

        Kazantsev
        & $-1/2$ & $-0.50$
        & $3/2$ & $+1.50$
        & $5/2$ & $+2.50$
        & \cite{1968JETP...26.1031K,Brandenburg:2022rqn} \\
        \hline

        white/Saffman
        & $0$ & $+0.00$
        & $2$ & $+2.00$
        & $3$ & $+3.00$
        & \cite{Carson1943,1967JFM....27..581S,Brandenburg:2022rqn} \\
        \hline

        blue
        & $1$ & $+1.00$
        & $3$ & $+3.00$
        & $4$ & $+4.00$
        & \cite{Thiele1969,Thiele1970,doyle2018colour,ghasemi2022different} \\
        \hline

        violet/Loytsyanskiy/Batchelor
        & $2$ & $+2.00$
        & $4$ & $+4.00$
        & $5$ & $+5.00$
        & \cite{Loytsyanskiy1939,NACA.TM.1079,Sidi1988,Brandenburg:2022rqn} \\

        \bottomrule
    \end{tabular}

    \label{tab:SpecIndNaming}
\end{table*}

The ``color'' convention stems from the fact that the perceived color of visible light is determined by the distribution of frequencies it contains. A spectrum of the same shape in another context (such as acoustics or, as in this work, turbulence) is named after the corresponding color. For the corresponding definitions, the reader is referred to \cite{doyle2018colour,ghasemi2022different}. These names were originally  coined for one-dimensional signals, such as time series, whereas $n$ refers to the spectral density in three dimensions. Table~\ref{tab:SpecIndNaming} identifies the two, so that, e.g., a white spectrum has a constant $P_{B}(k)$. Note that this identification is a choice, and not the only possible one: along a one-dimensional cut through an isotropic field (e.g., the time series recorded by a single probe, via Taylor's frozen-turbulence hypothesis~\cite{taylor1938spectrum}), a spectrum with $\alpha < 0$ shows the slope of $E_{B}$ rather than that of $P_{B}$~\cite{Pope2000}. A field that ``sounds'' pink to such a probe therefore has $n = -3$, not $n = -1$.

The first color after which a spectrum has been named, was \emph{white}, at the latest in 1943 \cite{Carson1943}, describing a spectrum with a uniform spectral density. The name rests on the early misconception that white light always holds equal power across the visible spectrum \cite{Newton1704,doyle2018colour}, whereas the physical definition and the perception of ``white'' are more complicated \cite{Thornton1971}. The term ``white spectrum'' itself was used even earlier, in 1926, this time, however, synonymously with ``continuous spectrum'' in the context of X-rays, again in analogy with visible light,  \cite{Chwolson1926ru,Chwolson1927de}.

Subsequently, \textit{pink} was the next color to be assigned to a specific spectrum in the literature, at the latest in 1960 \cite{Holmes1960}, although the way the term is used there makes clear that it was already in use before (which is true for most of the definitions here). It denotes a spectrum which decreases by $10\log_{10}2\simeq 3.01$ dB per doubling of the frequency/wavenumber, a definition still used today. This corresponds to the case $n=-1$.

After that, the next color to appear in the literature was \textit{red} noise, at the latest in 1962 \cite{Ward1962}, originally defined as any spectrum which decreases with frequency, unlike the flat white one, i.e.~$n<0$, again in analogy with light, since a spectrum dominated by low frequencies appears red to the human eye. Often, however, the term refers to the specific value $n=-2$ \cite{doyle2018colour,ghasemi2022different}, perhaps in order to make clear that it is ``further away'' from white than pink.

Among spectra whose density increases with frequency/wavenumber, the earliest to be mentioned in the literature was a \textit{blue} spectrum, in 1969 \cite{Thiele1969,Thiele1970}. However, this term might be the one with the largest number of definitions. In the original publication it was defined as the spectrum with $n=2$, while nowadays it usually corresponds to $n=1$ \cite{doyle2018colour,ghasemi2022different}. Moreover, ``blue'' may also simply mean \textit{any} spectrum with an index $n>0$, again in analogy with visible light, which appears blue if higher frequencies dominate.

The original definition of \textit{blue} coincides with that of \textit{violet} noise, for which the earliest reference we found is from 1988 \cite{Sidi1988}, where it is defined by $n=2$. Again, the term is occasionally also used to describe any spectrum beyond blue, i.e.~any value $n>1$. Somewhat confusingly, the term ``\textit{purple} noise'' had been assigned to the value $n=-3$ even before that (at the latest in 1976 \cite{Ward1976}), probably to indicate that purple is a so-called extra-spectral color, lying beyond red on a color wheel (and not equivalent to violet).

At first glance, the second convention, i.e.~naming spectra after the author who first described the corresponding turbulence, seems to be clearer. However, since it is not always obvious who in fact first described a given spectrum, and since some authors described several kinds, this convention can also lead to some confusion. As one can see from Tab.~\ref{tab:SpecIndNaming}, this is the case, for example, for Saffman and Batchelor turbulence.

A discussion of the assumptions and models underlying the different theoretically predicted turbulence spectra listed in Tab.~\ref{tab:SpecIndNaming} lies beyond the scope of this work; the interested reader is referred to the references given there. Instead, our goal is to provide an overview of the different conventions, so that different works can be compared, especially those in which the definitions are not stated clearly.

\subsection{The Integral Scale and Other Characteristic Length Scales} \label{sec:CorrLen}

When it comes to characteristic length scales, the situation is, if anything, more confusing than for the spectral index: the same words --- integral scale, correlation length, coherence length --- are used for different quantities, and different words for the same quantity. The purpose of this section is to discuss and derive possible expressions for the integral scale $\lI$ of the considered vector field, and to clear up some confusion regarding its interpretation and its relation to other quantities, such as the correlation length (a well-known issue across different fields \cite{BloeschlSivapalan1995}). In general, $\lI$ may be calculated via the formula
\begin{equation} \label{deflambdaI}
\lI \equiv \frac{2\pi}{\mathcal{C}_{\mathcal{F},2}}\Cl \frac{\int_{0}^{\infty} k^{1-\beta} P_{B}^{(\beta)}(k) \, {\rm d}k}{\int_{0}^{\infty} k^{2-\beta} P_{B}^{(\beta)}(k) {\rm d}k}\,,   
\end{equation}
where $\Cl$ is another convention parameter. In other words, the ratio of the two integrals is a weighted average of $1/k$, with weights given by the contribution of each wavenumber to $\Brms^{2}$, while the prefactor $2\pi/\mathcal{C}_{\mathcal{F},2}$ converts a wavenumber into a length. Since $1/k$ is largest at small $k$, $\lI$ is pulled toward the largest scales present, a point to which we return in Sec.~\ref{sec:singleS}. In the following, we present the arguments for the different values of $\Cl$ found in the literature.

First, we follow Ref.~\cite{Harari:2002dy} and use the Ansatz
\begin{equation} \label{CorrLen1}
\lI = \frac{\int_{0}^{\infty} \left< B_{i}(\mathbf{x}_{0}) B_{i}^{*}(\mathbf{x}_{0} + l \hat{\mathbf{u}}) \right>{\rm d}l}{\Brms^{2}} \stackrel{(\ref{CorrFuncGen}),(\ref{BrmsGen})}{=} \frac{\int_{0}^{\infty} \zeta_{ii}(l\hat{\mathbf{u}}){\rm d}l}{\zeta_{ii}(0)}\,,
\end{equation}
where $\hat{\mathbf{u}}$ is the unit vector in an arbitrary direction (due to isotropy, the result does not depend on it).

Using Eq.~(\ref{CorrFuncGen}), the expression for $\zeta_{ii}(l\hat{\mathbf{u}})$ becomes
\begin{align} 
\zeta_{ii}(l\hat{\mathbf{u}}) &= \frac{\CP}{\mathcal{C}_{{\rm \mathcal{F}},1}^{6}} \int \left( \delta_{ii} - \frac{k_{i}k_{i}}{k^{2}} \right) \frac{P_{B}^{(\beta)}(k)}{k^{\beta}} e^{-i \mathcal{C}_{{\rm \mathcal{F}},2} l \mathbf{k}\cdot \hat{\mathbf{u}}} \, {\rm d}^{3}k \nn\\
&= \frac{4\pi\CP}{\mathcal{C}_{{\rm \mathcal{F}},1}^{6}} \int P_{B}^{(\beta)}(k) e^{-i \mathcal{C}_{{\rm \mathcal{F}},2} k l \cos\theta_{k}} \, k^{2-\beta} \sin\theta_{k} \, {\rm d}\theta_{k}{\rm d}k \nn\\
&= \frac{8\pi \CP}{\mathcal{C}_{{\rm \mathcal{F}},1}^{6}} \int P_{B}^{(\beta)}(k) \frac{\sin\left( \mathcal{C}_{{\rm \mathcal{F}},2} k l \right)}{ \mathcal{C}_{{\rm \mathcal{F}},2}k l} k^{2-\beta} {\rm d}k\,.
\end{align}
With this, Eq.~(\ref{CorrLen1}) may be reformulated as
\begin{align}
\lI &= \frac{8\pi \CP}{\mathcal{C}_{{\rm \mathcal{F}},1}^{6}} \frac{\int k^{2-\beta} P_{B}^{(\beta)}(k) \int_{0}^{\infty} \frac{\sin\left( \mathcal{C}_{{\rm \mathcal{F}},2} k l \right)}{\mathcal{C}_{{\rm \mathcal{F}},2} k l} \, {\rm d}l\,{\rm d}k}{\Brms^{2}} \nn\\
&= \frac{4\pi^{2}\CP}{\mathcal{C}_{{\rm \mathcal{F}},1}^{6} \mathcal{C}_{{\rm \mathcal{F}},2}} \frac{\int k^{1-\beta} P_{B}^{(\beta)}(k) \, {\rm d}k}{\Brms^{2}} \nn\\
&\stackrel{(\ref{BrmsGen})}{=}\frac{\pi}{2\mathcal{C}_{{\rm \mathcal{F}},2}} \frac{\int k^{1-\beta} P_{B}^{(\beta)}(k) \, {\rm d}k}{\int k^{2-\beta} P_{B}^{(\beta)}(k) \, {\rm d}k}\,,
\end{align}
i.e., by comparison with Eq.~(\ref{deflambdaI}), this definition corresponds to $\Cl = 1/4$, one of the standard values used in the literature \cite{MoninYaglom1965vol2}.

There are also authors who distinguish between different kinds of integral scales, such as the \emph{perpendicular/lateral length scale} and the \emph{longitudinal} one \cite{BatchelorBook1953,Pope2000}, or even a generalized tensor-like version \cite{McComb1990,MathieuScott2000}. However, either of these is occasionally also called \textit{the} integral scale \cite{Hinze1959,Lesieur1987,Davidson2004} or the correlation length \cite{Agostini1950}. For a divergence-free field, the longitudinal integral scale is obtained by replacing $\Brms^{2}$ with $\frac{2}{3}\Brms^{2}$ in Eq.~(\ref{CorrLen1}) (since the longitudinal correlation function $\zeta_{LL}$ satisfies $\zeta_{LL}(0) = \Brms^{2}/3$ and $\int_{0}^{\infty}\zeta_{LL}\,{\rm d}l = \frac{1}{2}\int_{0}^{\infty}\zeta_{ii}\,{\rm d}l$), such that $\Cl = 3/8$, a value used, for example, in Ref.~\cite{Corrsin1959}. Likewise, the lateral integral scale ($L_{NN}$) is half the longitudinal one ($L_{LL}$), such that the three scales differ by fixed factors, $L_{NN} : \lI : L_{LL} = 1/2 : 2/3 : 1$ --- but only because the field is divergence-free.

In fact, the historically first definition of a characteristic length for turbulence, introduced in 1935 in Ref.~\cite{Taylor1935}, the correlation length is calculated as the lateral version, however for only a single velocity component, which introduces an additional factor of $1/2$, such that we get $\mathcal{C}_{\lambda} = 3/16$. It is described therein as ``a possible definition of the \emph{average size of the eddies}'' and which was first called integral scale in English (in the context of turbulence) in 1947~\cite{Batchelor1947} (the term itself had appeared slightly earlier for a different quantity; see below). Another, more technical, early interpretation of the quantity, from the now standard textbook by Batchelor \cite{BatchelorBook1953}, is that it describes the ``linear extent of the region within which [turbulent fields] are appreciably correlated''.

Another possibility to arrive at the value of $\Cl$ is to start directly from the definition containing the spectral integrals, i.e.~Eq.~(\ref{deflambdaI}), and to set $\Cl = 1$, motivated by the general relation $L=(2\pi/\mathcal{C}_{\mathcal{F},2})/k$ \cite{Pouquet1999}. Some works also derive this expression from a relation to the energy density, cf.~\cite{Campanelli:2007tc,durrer2013a,caprini2015a}; however, that relation is usually provided without further explanation. Still, $\Cl = 1$ is used, especially in the astrophysics community for intergalactic magnetic fields, cf.~\cite{EnqvistPMF,Cho:2009yp}.

A more systematic approach to the value of $\Cl$ is given in Ref.~\cite{shukurov2021astrophysical}, where the authors distinguish between vector and scalar fields. For \textit{vector} fields, they define the integral scale as $L_{\rm int} = \left<(2\pi/\mathcal{C}_{\mathcal{F},2})/k\right>_{k}$, again arriving at $\Cl = 1$ and hence, as described above, $\Cl = 3/8$ for the longitudinal integral scale. On the other hand, using the same approach for a \textit{scalar} field, they obtain $\Cl = 1/4$.


\medskip

On a historical note (for more historical context regarding early theoretical approaches to turbulence, see \cite{atmos15040494}), the term \emph{integral scale} was introduced for the very first time by Kolmogorov in 1941, in Russian \cite{ProcUSSRAcadSci.32.19} (for a translation, see \cite{ProcRSocLondonA.434.15}), with reference to one of his earlier works \cite{ProcUSSRAcadSci.31.538}, in which he gave its actual definition (under the name \emph{scale of turbulence}),
\begin{equation}
\lI^{\rm Kolmogorov} \equiv \left(\frac{\Lambda}{\zeta_{ii}(0)} \right)^{\frac{1}{5}}\,,
\end{equation}
where $\Lambda$ is the Loytsyanskiy invariant. In fact, the actual first appearance of the term \emph{integral scale} in English, in 1946 \cite{Batchelor1946}, refers to the concept defined in these publications. The quantity defined by an equation similar to Eq.~(\ref{CorrLen1}), on the other hand, was first called \emph{correlation length (scale)} in 1948, in Ref.~\cite{Frenkiel1948}, while the term itself, without a definition, can be traced back to at least 1937 \cite{dryden1937recent} (as \emph{correlation distance}) or 1940 (in astrophysics) \cite{Zwicky1940}. 

\noindent\paragraph*{The macroscale, or Taylor's integral scale.} This concept is related to the previous ones~\cite{Taylor1939}, even though in 1949 it was still described as being only ``vaguely'' defined\cite{1949NCim....6S.279O}, namely as
\begin{equation}
L_{\rm macro} = \min \left\{x \; \Bigg| \;\frac{\zeta_{ii}(\mathbf{x})}{\zeta_{ii}(0)} < Z \right\}
\end{equation}
for some arbitrary threshold $Z$. The quantity given by this definition, more specifically its perpendicular version, has also been called \emph{correlation distance} in some classic literature \cite{Hinze1959}. However, it was argued as early as 1951 that the macroscale should be defined by Eq.~(\ref{CorrLen1}) \cite{LinShen1951}.

\noindent\paragraph*{Peak scales.} There is also a number of publications which define the integral scale as the scale \textit{where most magnetic energy is
concentrated} \cite{EnqvistPMF}, or by a similar statement \cite{Davidson2004,banerjee2004a,2022PhRvL.129e4501G}, which probably originates from the 1949 formulation that the integral scale specifies the \textit{size of the energy-containing eddies} \cite{BatchelorTownsend1949}. This interpretation, however, although related to the actual definition (\ref{CorrLen1}), requires certain assumptions on the spectral shape of $P_{B}^{(\beta)}(k)$ and therefore cannot be regarded as universal. Using Eq.~(\ref{BrmsGen}), one can define this peak scale as
\begin{equation} \label{2piLE}
L_{{\rm peak},a} = \frac{2\pi}{\mathcal{C}_{{\rm \mathcal{F}},2}} / {\rm argmax}_{k} \left[ k^{a-\beta} P_{B}^{(\beta)}(k)\right] \,,
\end{equation}
where $a$ is an exponent which depends on how exactly the statement ``most of the energy'' is understood. As suggested by Refs.~\cite{Cho:2009yp,ryu2012a}, for $a=1$, $a=2$, and $a=3$ the scale may be called the \textit{peak scale of the spectrum of the projected field}, the \textit{peak scale of the spectrum of the field}, and the \textit{largest energy-containing scale of the field}, respectively. Since $k^{a-\beta}P_{B}^{(\beta)} \propto k^{a}P_{B}$, the case $a = 2$ corresponds to the peak of $E_{B}(k)$, and $a = 3$ to the peak of $S_{B}(k)$, i.e.~of the energy per logarithmic interval of wavenumber.

\noindent\paragraph*{Outer scale.} Finally, another (verbal) definition of the \emph{integral/correlation (length) scale} is that it is the \textit{size of the largest eddies}, an idea which can be traced back to at least 1948 \cite{BatchelorTownsend1948} and which is still in use \cite{MathieuScott2000}, i.e.
\begin{equation}
L_{\rm max} =  \frac{2\pi}{\mathcal{C}_{\mathcal{F},2}} / \min\left\{ k \; \Big| \; P_{B}^{(\beta)}(k) > 0 \right\}\,.
\end{equation}
Like $L_{{\rm peak},a}$, however, this is a rather ``diffuse'' interpretation, which is highly sensitive to the shape of the spectrum and does not necessarily give the same result as the actual definition. As has been pointed out in Ref.~\cite{TennekesLumley1972}, a better term for this scale, which is also used in the literature, is \emph{outer scale}.

\paragraph*{Other nomenclature.} 
Some publications, such as Ref.~\cite{banerjee2004a}, also use the term \emph{coherence length (scale)}. We do not recommend this for two reasons. Firstly, this term has another meaning in other (but related) fields, such as optics, which might lead to confusion when both are involved. Secondly, \textit{if} the term is used to describe a turbulence length scale, it is, according to its standard interpretation, intrinsically connected to a specific time scale (classically the eddy lifetime \cite{Maestrello1968}), similarly to the \emph{Lagrangian integral scale} \cite{Taylor1935,TennekesLumley1972}.

Another possibility to define a characteristic length is to identify it with \textit{the scale at which energy is injected} \cite{2001RvMP...73..913F}. While this may certainly be regarded as a relevant scale for (driven) turbulence, it is not necessarily connected to the integral definition above, and hence may lead to confusion. Still, it is used in the literature \cite{1998PhRvE..57.3703K,Falgarone1999,Schmidt2014,balogh2014microphysics,2022PhRvL.128a4501P}.

In summary, all definitions based on Eqs.~(\ref{deflambdaI}) and (\ref{CorrLen1}) can be converted into one another exactly, as they differ only in the value of $\Cl$; the peak and outer scales depend on the shape of the spectrum. How large this dependence is one cannot generally know. In the next section, we quantify it for power-law spectra.

\section{Parametrization of Broken Power-Law Spectra} \label{sec:PowerLawParam}

Having specified the conventions, we now turn to the practical problem that motivated this work: how to construct a spectrum with prescribed $\Brms^{2}$ and $\lI$. We consider broken power laws, i.e.~spectra composed of $N$ power-law segments, which are general enough to describe most spectra used in practice, and simple enough to be treated analytically. Their most general form is
\begin{align} \label{GeneralBroken}
P_{B}^{(\beta)}(k) &= \sum_{i=1}^{N} P_{B,i}^{(\beta)}(k) \nn\\
&= \frac{\Brms^{2}}{k_{\rm ref}^{3-\beta}}\sum_{i=1}^{N} A_{i}  \left(\frac{k}{k_{\rm ref}}\right)^{n_{i}^{(\beta)}} \Pi_{k_{{\rm min},i}}^{k_{{\rm max},i}}(k)\,,
\end{align}
where $A_{i}$, $n_{i}^{(\beta)}$, $k_{{\rm min},i}$, and $k_{{\rm max},i}$ are the normalization factor, the spectral index, and the minimal and maximal wavenumbers of the $i$th contribution, respectively, while $k_{\rm ref} = k_{\rm ref}(\lI)$ is a reference wavenumber, to be determined through $\lI$, and $\Pi_{x_{1}}^{x_{2}}$ is the boxcar function, given by
\begin{equation}
\Pi_{x_{1}}^{x_{2}}(x) = H_{\rm step}(x-x_{1}) - H_{\rm step}(x-x_{2})\,,
\end{equation}
where $H_{\rm step}(x)$ is the Heaviside step function with $H_{\rm step}(0)=1$. Hence, $\Pi_{x_{1}}^{x_{2}}(x)$ is $1$ for $x_{1} \le x < x_{2}$ and $0$ everywhere else. 

For the following considerations it is necessary, for a given $a$, to calculate the integral
\begin{align} \label{PBintegral}
&\int_{0}^{\infty} P_{B}^{(\beta)}(k) \,k^{a}\,{\rm d}k = \Bigg[\sum_{\{i|n_{i}^{(\beta)}= -a-1\}} \frac{A_{i}}{k_{\rm ref}^{n_{i}^{(\beta)}}}  \ln \left( \frac{k_{{\rm max},i}}{k_{{\rm min},i}} \right)\nn\\
&+ \sum_{\{i|n_{i}^{(\beta)}\neq - a -1\}} \frac{A_{i}}{k_{\rm ref}^{n_{i}^{(\beta)}}} \frac{k_{{\rm max},i}^{n_{i}^{(\beta)}+a+1} - k_{{\rm min},i}^{n_{i}^{(\beta)}+a+1}}{n_{i}^{(\beta)}+a+1} \Bigg] \frac{\Brms^{2}}{k_{\rm ref}^{3-\beta}}\,.
\end{align}
By expressing the relevant wavenumbers $k_{{\rm min},i}$ and $k_{{\rm max},i}$ relative to  $k_{\rm ref}$, i.e.
\begin{align}
&\kappa_{i} \equiv \frac{k_{{\rm min},i}}{k_{\rm ref}}\,, \nn\\
&r_{i} \equiv \frac{k_{{\rm max},i}}{k_{{\rm min},i}} = \frac{ k_{{\rm max},i}}{\kappa_{i} k_{\rm ref}}\,, 
\end{align}
Eq.~(\ref{PBintegral}) becomes
\begin{align} \label{PBintegralR}
&\int_{0}^{\infty} P_{B}^{(\beta)}(k) k^{a}\,{\rm d}k = \Brms^{2} k_{\rm ref}^{a+\beta-2} \Bigg[\sum_{\{i|n_{i}^{(\beta)}= -a-1\}} A_{i} \ln \left( r_{i} \right)\nn\\
&+ \sum_{\{i|n_{i}^{(\beta)}\neq - a - 1 \}}  A_{i} \kappa_{i}^{n_{i}^{(\beta)}+ a + 1}\frac{r_{i}^{n_{i}^{(\beta)}+ a + 1} - 1}{n_{i}^{(\beta)}+a+1} \Bigg]
\end{align}

In order to simplify the expressions in the following, we introduce a generalized version of the exponential and logarithm functions, given by
\begin{align} \label{qexp}
\exp_{\tilde{q}}(x) &\equiv \lim_{\tilde{q}'\rightarrow \tilde{q}} \left[ 1 + \tilde{q}' x \right]^{\frac{1}{\tilde{q}'}} =
\begin{cases}
\exp (x)\,, & \tilde{q}=0\,, \\
\left[ 1 + \tilde{q}x \right]^{\frac{1}{\tilde{q}}}\,, & {\rm else},
\end{cases}
\end{align}
and
\begin{equation} \label{qln}
\ln_{\tilde{q}}(x) \equiv \lim_{\tilde{q}'\rightarrow \tilde{q}} \frac{x^{\tilde{q}'}-1}{\tilde{q}'} =
\begin{cases}
\ln (x)\,, & \tilde{q}=0\,, \\
\dfrac{x^{\tilde{q}}-1}{\tilde{q}}\,, & {\rm else},
\end{cases}
\end{equation}
known as the $\tilde{q}$-exponential and $\tilde{q}$-logarithm, respectively \cite{2008PhyA..387.5679M} (here $\exp(x)$ and $\ln(x)$ denote the natural exponential and logarithm). Note that this definition differs from the similar one given by Tsallis \cite{tsallis1988a,YAMANO2002486} for his generalizations of these functions, which corresponds to $\tilde{q} = 1-q$ in terms of his index $q$. The $\tilde{q}$-logarithm also has a simple interpretation, $\ln_{\tilde{q}}(r) = \int_{1}^{r} t^{\tilde{q}-1}\,\dd t$: it is the integral of a power law over a dynamic range $r$, which is precisely why it appears here. 

Using this, Eq.~(\ref{PBintegralR}) may be expressed as
\begin{align} \label{PBintegralR1}
&\int_{0}^{\infty} P_{B}^{(\beta)}(k) k^{a}\,{\rm d}k \nn\\
&= \Brms^{2} k_{\rm ref}^{a+\beta-2} \sum_{i} A_{i} \kappa_{i}^{n_{i}^{(\beta)}+a+1} \ln_{n_{i}^{(\beta)}+a+1}(r_{i})\,.
\end{align} 

Now the dimensionless prefactors $A_{i}$ may be determined through the conditions imposed on the spectrum.

\subsection{General Form of $P_{B}(k)$}

First, we reformulate the general spectrum given by Eq.~(\ref{GeneralBroken}) in terms of $\kappa_{i}$ and $r_{i}$,
\begin{align} \label{PBgenkappar}
P_{B}^{(\beta)}(k) &= \sum_{i=1}^{N} P_{B,i}^{(\beta)}(k) \nn\\
&= \frac{\Brms^{2}}{k_{\rm ref}^{3-\beta}}\sum_{i=1}^{N} A_{i}  \left(\frac{k}{k_{\rm ref}}\right)^{n_{i}^{(\beta)}} \Pi_{k_{\rm ref}\kappa_{i}}^{k_{\rm ref}\kappa_{i}r_{i}}(k)\,.
\end{align}

This general case of a discontinuous $P_{B}(k)$ (where the different contributions can even overlap) might be relevant if different independent processes contribute to the overall magnetic field. We now compute the prefactors $A_{i}$ through unnormalized weights $w_{i}$, which measure the contribution of the component $P_{B,i}$ to the overall energy density of the field, i.e.
\begin{equation}
w_{i} \propto \int_{k_{{\rm min},i}}^{k_{{\rm max},i}} k^{2-\beta} P_{B,i}^{(\beta)}(k) \,{\rm d}k\,.
\end{equation}

In order to fulfill the relations (\ref{BrmsGen}) and (\ref{deflambdaI}), which here read
\begin{align} 
\Brms^{2} = \Crms \Brms^{2} \sum_{i} A_{i} \kappa_{i}^{\psi_{i}} \ln_{\psi_{i}}(r_{i})\,,
\end{align}
and
\begin{equation}
\lI = \frac{2\pi/\mathcal{C}_{\mathcal{F},2}}{k_{\rm ref}} \Cl\frac{\sum_{i} A_{i} \kappa_{i}^{\psi_{i}-1} \ln_{\psi_{i}-1}(r_{i})}{\sum_{i} A_{i} \kappa_{i}^{\psi_{i}} \ln_{\psi_{i}}(r_{i})}\,,
\end{equation}
we can state that $A_{i}$ has to have the form
\begin{align} \label{Aipi}
A_{i} = \frac{\Crms^{-1}}{\kappa_{i}^{\psi_{i}}\ln_{\psi_{i}}(r_{i})} \frac{w_{i}}{\sum_{j}w_{j}} \,,
\end{align}
while $k_{\rm ref}$ has to be
\begin{equation} \label{knorm}
k_{\rm ref} = \frac{2\pi/\mathcal{C}_{\mathcal{F},2}}{\lI} \Cl \frac{\sum_{i} \frac{w_{i}}{\kappa_{i}} \frac{\ln_{\psi_{i}-1}(r_{i})}{\ln_{\psi_{i}}(r_{i})}}{\sum_{i} w_{i}}\,.
\end{equation}
Here, we introduced the universal index $\psi_{i}$,
\begin{align}
\psi_{i} &\equiv n_{i}^{(\beta)} - \beta + 3\,,
\end{align}
which we call universal because its numerical value is independent of the chosen $\beta$; in fact, $\psi_{i}$ coincides with the index $p_{i}$ of the logarithmic spectrum $S_{B}$. Since $S_{B}$ is the energy per logarithmic interval of wavenumber, $\psi_{i}$ tells at a glance where the energy of a segment resides: at its small-$k$ end for $\psi_{i} < 0$, and at its large-$k$ end for $\psi_{i} > 0$.

The advantage of this formulation is that the parameters $\kappa_{i}$, $r_{i}$, and $w_{i}$ can be chosen to have any convenient value as long as they fulfill the relations
\begin{equation} \label{krwCond}
\kappa_{i}>0\,,\,r_{i}>1\,, w_{i}>0
\end{equation}
for all $i$. In an algorithmic implementation this gives the user plenty of freedom when choosing the parameter values, hence reducing the possible mistakes which might occur if the allowed parameter values were restricted too much.

For the $N$ power-law ranges, we have $4N$ free parameters in total, namely $N$ values each of $w_{i}$, $n_{i}^{(\beta)}$ (or $\psi_{i}$), $\kappa_{i}$, and $r_{i}$. Since the overall shape of the spectrum is fully determined by these quantities, we call them the shape parameters. Two of them are redundant, however: only the ratios of the $w_{i}$ matter, and a common rescaling of all $\kappa_{i}$ is absorbed by $k_{\rm ref}$. One $w_{j}$ and one $\kappa_{j}$ can therefore always be set to unity.

\begin{figure}[htp]
    \centering
    \includegraphics[width=1.0\columnwidth]{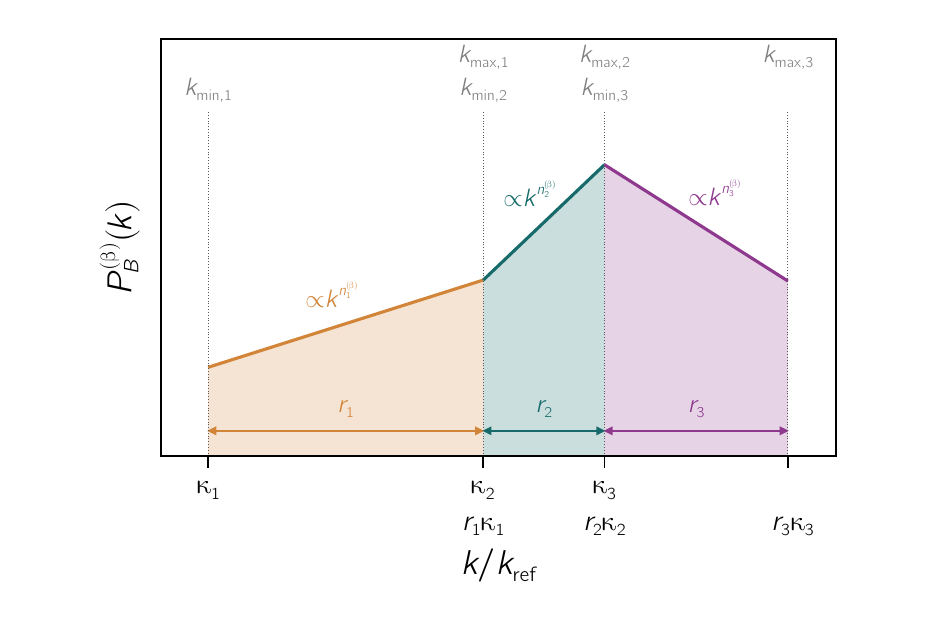} 
    \caption{Visualization of the definitions in Sec.~\ref{sec:continuous} for $N=3$. The three ranges are color-coded by \textit{orange} ($i=1$), \textit{green} ($i=2$), and \textit{violet} ($i=3$)}
    \label{fig:rangesPlot}
\end{figure}

In general, we can therefore construct a broken power-law spectrum according to the following procedure:

\medskip

\noindent\fbox{%
\begin{minipage}{\dimexpr\columnwidth - 2\fboxsep - 2\fboxrule\relax}
    \textbf{Recipe: Broken power-law spectrum with $N$ ranges for given $\Brms^{2}$ and $\lI$.}

    \medskip
    \noindent\emph{Inputs.} 
    \begin{itemize}[noitemsep, nolistsep]
        \item The physical values ($\Brms$ and $\lI$).
        \item The convention parameters ($\beta$, $\Cl$, $\Crms = 8\pi \CP / \CF{1}^6$, $\CF{2}$).
        \item The shape parameters ($\psi_{i} = n_{i}^{(\beta)} - \beta + 3$, $\kappa_{i}$, $r_{i}$, and $w_{i}$ for $i=1,...,N$) and, if present, constraints among them. If $\nu$ independent constraints are given, only $4N-\nu$ shape parameters have to be provided. 
    \end{itemize}

    \medskip
    \noindent\emph{Procedure.} 
    \begin{enumerate}[noitemsep, nolistsep]
        \item If constraints are given (see above), calculate the remaining shape parameters from them.
        \item Compute the $A_{i}$ and $k_{\rm ref}$ according to Eqs.~(\ref{Aipi}) and (\ref{knorm}), respectively.
    \end{enumerate}

    \medskip
    \noindent\emph{Output.} 
    \begin{itemize}[noitemsep, nolistsep]
        \item The broken power-law spectrum given by Eq.~(\ref{PBgenkappar}), with the prescribed $\Brms^{2}$ and $\lI$.
    \end{itemize}
    
\end{minipage}
}
\medskip

\subsection{Continuous $P_{B}(k)$} \label{sec:continuous}

In the following, we consider the case in which the only condition imposed is that the power spectrum has to be continuous, with $N$ non-overlapping contributions of different spectral indices $n_{i}^{(\beta)}$. This scenario is used fairly often; in particular, one often assumes that after some appropriate time the field consists of two components (i.e.~$N=2$) -- a small-scale tail with a Kolmogorov or Iroshnikov-Kraichnan spectral index $\psi_{2}$ (see above), and a large-scale contribution with $\psi_{1}>0$.

Without loss of generality, we order the ranges such that $k_{{\rm min},1} < ... < k_{{\rm min},N}$, and require $k_{{\rm max},i} = k_{{\rm min},i+1}$ for $i=1,...,N-1$, which translates to $N-1$ constraints of the form
\begin{equation} \label{reckappa}
\kappa_{i+1} = r_{i} \kappa_{i}\,,
\end{equation}
%
%
which are visualized in Fig.~\ref{fig:rangesPlot}. With this, we can then formulate the $N-1$ constraints for continuity (for $i=1,...,N-1$) as
\begin{equation}
A_{i} \left( \frac{k_{{\rm min},i+1}}{k_{\rm ref}}\right)^{n_{i}^{(\beta)}} = A_{i+1} \left( \frac{k_{{\rm min},i+1}}{k_{\rm ref}}\right)^{n_{i+1}^{(\beta)}}\,,
\end{equation}
and therefore
\begin{equation}
A_{i} \kappa_{i+1}^{n_{i}^{(\beta)}} = A_{i+1} \kappa_{i+1}^{n_{i+1}^{(\beta)}}\,,
\end{equation}
or, using Eq.~(\ref{Aipi}),
\begin{equation} \label{recGen}
\frac{w_{i+1}}{w_{i}}  = \frac{\ln_{\psi_{i+1}}(r_{i+1})}{\ln_{\psi_{i}}(r_{i})} \left(\frac{\kappa_{i+1}}{\kappa_{i}}\right)^{\psi_{i}}\,.
\end{equation}

Equation~(\ref{recGen}) has a transparent meaning. Since $\kappa_{i+1}/\kappa_{i} = r_{i}$ and $\ln_{\tilde{q}}(x)/x^{\tilde{q}} = \ln_{-\tilde{q}}(x)$, it states that $w_{i+1}/w_{i} = \ln_{\psi_{i+1}}(r_{i+1})/\ln_{-\psi_{i}}(r_{i})$: the energy ratio of two adjacent segments is the ratio of their power-law integrals, each measured from the node they share, where the spectrum is continuous.

With $2(N-1)$ constraints resulting from the continuity requirement, $2N+2$ of the originally $4N$ shape parameters remain free. Assuming, as is usually the case, that the $N$ values of $n_{i}^{(\beta)}$ (or, equivalently, $\psi_{i}$) are known, $N+2$ shape parameters have to be provided, while the remaining ones can be determined using Eqs.~(\ref{reckappa}) and (\ref{recGen}).

There are now different scenarios depending on the kind of problem:

\paragraph{All $\kappa_{i}$ are known.} Here, the quotient $r_{N} = k_{{\rm max},N}/k_{{\rm min},N}$ has to be provided. Then the remaining $r_{i}$ may be easily calculated from Eq.~(\ref{reckappa}), namely for $i=1,...,N-1$ by
\begin{equation}
r_{i} = \frac{\kappa_{i+1}}{\kappa_{i}}\,.
\end{equation}
On the other hand, by setting $w_{j}=1$ for a fixed $j$, one can calculate all the other $w_{i}$ recursively as
\begin{align}
w_{i+1} &= w_{i} \frac{\ln_{\psi_{i+ 1}}\left(r_{i+1}\right)}{\ln_{\psi_{i}}\left(\frac{\kappa_{i+1}}{\kappa_{i}}\right)} \left(\frac{\kappa_{i+1}}{\kappa_{i}}\right)^{\psi_{i}}\,, \nn\\
w_{i-1} &= w_{i} \frac{\ln_{\psi_{i- 1}}\left(\frac{\kappa_{i}}{\kappa_{i-1}}\right)}{\ln_{\psi_{i}}\left(\frac{\kappa_{i+1}}{\kappa_{i}}\right)} \left(\frac{\kappa_{i-1}}{\kappa_{i}}\right)^{\psi_{i-1}}\,.
\end{align}

\paragraph{All $r_{i}$ are known.} In this case we can simply choose $w_{j}=1$ and $\kappa_{j}=1$ for a fixed $j$. The remaining $\kappa_{i}$ may be calculated recursively via
\begin{align}
\kappa_{i+1} &= \kappa_{i} r_{i} \,,\nn\\
\kappa_{i-1} &= \frac{\kappa_{i}}{r_{i-1}}\,, 
\end{align}
from which the $w_{i}$ may be determined via
\begin{align}
w_{i+1} &= w_{i} r_{i}^{\psi_{i}}\frac{\ln_{\psi_{i+1}}(r_{i+1})}{\ln_{\psi_{i}}(r_{i})}  \nn\\
w_{i-1} &= \frac{w_{i}}{r_{i-1}^{\psi_{i-1}}} \frac{\ln_{\psi_{i-1}}(r_{i-1})}{\ln_{\psi_{i}}(r_{i})} 
\end{align}

\paragraph{All $w_{i}$ are known.} Eq.~(\ref{recGen}) may be reformulated into an incremental recursive prescription,
\begin{equation} \label{riplus1a}
r_{i+1} = \exp_{\psi_{i+1}}\left[\frac{\ln_{\psi_{i}}(r_{i})}{r_{i}^{\psi_{i}}} \frac{w_{i+1}}{w_{i}}\right] \,.
\end{equation}
As derived in Appendix~\ref{sec:rAppendix}, in order to fulfill the default conditions (\ref{krwCond}), the $r_{i}$ inserted into Eq.~(\ref{riplus1a}) have to satisfy the relation
\begin{equation}
\begin{cases}
1 < r_{i} < \exp_{-\psi_{i}}\left( - \frac{1}{\psi_{i+1}} \frac{w_{i}}{w_{i+1}} \right)\,, & \psi_{i+1} < \min\left(0,-\frac{w_{i}}{w_{i+1}}\psi_{i} \right)\,,\\
1 < r_{i} \,, & {\rm else}\,.
\end{cases}
\end{equation}
Note that here one has to provide an initial value for $r_{1}$, from which all the other values are calculated incrementally. In addition, one has to provide a value for $\kappa_{1}$, from which the other $\kappa_{i}$ may be calculated as
\begin{equation}
\kappa_{i+1} = r_{i} \kappa_{i}\,.
\end{equation}
A convenient choice is $\kappa_{1}=1$, which is equivalent to setting $k_{\rm ref} = k_{{\rm min},1}$.

\paragraph{A grid-based approach.} In a grid-based simulation, the result must satisfy $k_{{\rm min},1} \geq k_{\rm box}$ and $k_{{\rm max},N} \leq k_\text{Nyq}$, where $k_\text{box}$ and $k_\text{Nyq}$ are the smallest and largest wavenumbers of the grid. If we want the spectrum to fill the whole grid, then $k_{{\rm min},1} = k_\text{box}$ and $k_{{\rm max},N} = k_\text{Nyq}$ are set. Note that moving a single node (i.e.~a break wavenumber $k_{{\rm min},i} = k_{{\rm max},i-1}$), with the others being held constant, shifts the energy content monotonically to larger or smaller values of $k$, which implies that $\lI$ is a monotonic function of the position of that node. The solution is thus unique, can be found by bisection, and exists if the prescribed value of $\lI$ lies between the values obtained when the free node merges with either of its neighbors. For instance, for a violet spectrum ($n_{1} = 2$) with a Kolmogorov tail, on a grid with $k_\text{Nyq} / k_\text{box} = 128$, the integral scale is constrained to $0.0024 \lesssim \lI / L_\text{box} \lesssim 0.10$ for $\Cl = 1/4$, where $L_\text{box} = 2\pi / (\mathcal{C}_{\mathcal{F},2} k_\text{box})$; the upper and lower limits are the values for a pure Kolmogorov and a pure violet spectrum, respectively.

If we have a grid with a given number of grid points $\mathcal{N}_{\rm grid}$ per dimension, we get the condition
\begin{equation} \label{gridbased}
\frac{k_{{\rm max},N}}{k_{{\rm min},1}} = \frac{\kappa_{N}r_{N}}{\kappa_{1}} = \frac{\mathcal{N}_{\rm grid}}{g}\,,
\end{equation}
i.e.~with this additional condition, $N+1$ shape parameters are left, which may be chosen according to one of the strategies above. Here, $g$ is a fixed parameter connected to the sampling requirement of the grid (e.g. $g=2$ if the spectrum extends from $k_\text{box}$ to $k_\text{Nyq}$).

\vspace{0.5cm}

We now apply the developed formalism to two simple but important examples. The first one is a single power law, i.e.~$N=1$. While this is not a realistic example for actual physical systems, it is often used in simulations for which only a small dynamic range is available. The second one is a continuous spectrum with two power-law components, i.e.~$N=2$. This model is often used since, for turbulence, one can assume a Kolmogorov spectrum at small scales, while at large scales one usually assumes a white ($n=0$) or violet ($n=2$) spectrum \cite{Jedamzik:2010cy,Saveliev:2012ea}.

\subsubsection{Single Power Law} \label{sec:singleS}

For the $N=1$ case, we set $w_{1}=1$ and define $\kappa \equiv \kappa_{1}$, $r\equiv r_{1}$, and $\psi\equiv\psi_{1}$, such that Eq.~(\ref{GeneralBroken}) becomes
\begin{equation} \label{SinglePowerLaw}
P_{B}^{(\beta)}(k) = \frac{\Brms^{2}}{k_{\rm ref}^{3-\beta}} A \left(\frac{k}{k_{\rm ref}}\right)^{n^{(\beta)}} \Pi_{\kappa k_{{\rm ref}}}^{\kappa rk_{{\rm ref}}}(k)\,,
\end{equation}
while Eqs.~(\ref{Aipi}) and (\ref{knorm}) become 
\begin{align} \label{Asingle}
A \equiv A_{1} = \frac{\Crms^{-1}}{\kappa^{\psi}\ln_{\psi}(r)} 
\end{align}
and
\begin{align} \label{k0single}
k_{\rm ref} = \frac{2\pi/\mathcal{C}_{\mathcal{F},2}} {\lI} \Cl \frac{\ln_{\psi-1}(r)}{\kappa\ln_{\psi}(r)}\,,
\end{align}   
respectively.

Now, there are different ways to choose $\kappa$ and $r$, the two parameters through which the range of possible wavenumbers is expressed for fixed values of $\lI$ and $\Brms$. Note, however, that the spectrum itself depends only on $r$ (for a given $\psi$): according to Eq.~(\ref{k0single}), $k_{\rm min} = \kappa k_{\rm ref}$ is independent of $\kappa$, which therefore only fixes the position of the reference wavenumber $k_{\rm ref}$.


On the one hand, we can demand 
\begin{equation}
k_{\rm ref} = \frac{2 \pi / \mathcal{C}_{{\rm \mathcal{F}},2}}{\lI} \,,    
\end{equation}
i.e.~for the reference wavenumber $k_{\rm ref}$ to correspond to the integral scale. Then Eq.~(\ref{k0single}) gives
\begin{align} 
\kappa = \Cl \frac{\ln_{\psi-1}(r)}{\ln_{\psi}(r)}\,,
\end{align}   
and therefore Eq.~(\ref{Asingle}) becomes
\begin{equation}
A = \frac{\Crms^{-1}}{\Cl^{\psi}}\frac{[\ln_{\psi}(r)]^{\psi-1}}{[\ln_{\psi-1}(r)]^{\psi}}\,.
\end{equation}

\begin{figure}[t]
    \centering   \includegraphics[width=1.0\columnwidth]{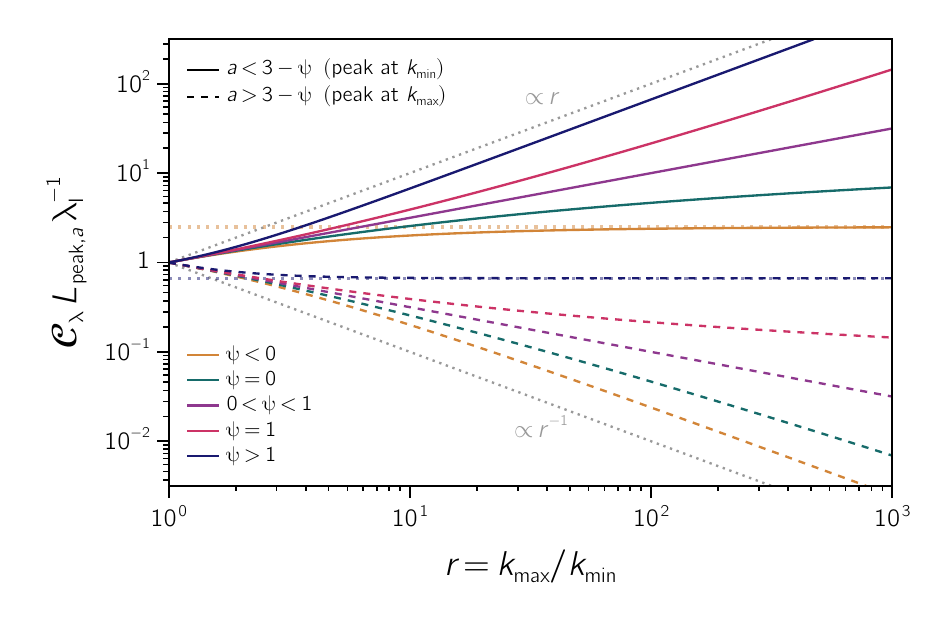} 
    \caption{The ratio $L_{{\rm peak},a}/\lI$, normalized by $\mathcal{C}_{\lambda}^{-1}$, as a function of $r$ for the five color-coded regimes of $\psi$. The solid and dashed lines correspond to the cases $a<3-\psi$ and $a>3-\psi$, respectively. The colored dotted lines represent asymptotic values for $r\rightarrow\infty$ for the indicated values of $\psi$.}
    \label{fig:singleExamples}
\end{figure}

On the other hand, one can set $\kappa = 1$ (upper sign in the following) or $\kappa = 1/r$ (lower sign in the following), such that the reference wavenumber $k_{\rm ref}$ becomes the smallest (i.e.~$k_{\rm ref} = k_{\rm min}$), or the largest (i.e.~$k_{\rm ref} = k_{\rm max}$) wavenumber, respectively. Then, Eqs.~(\ref{Asingle}) and (\ref{k0single}) become
\begin{align} \label{Asingle1}
&A = \frac{\Crms^{-1}r^{\frac{1\mp 1}{2}\psi}}{\ln_{\psi}(r)} 
\end{align}
and
\begin{align} \label{k0single1}
&k_{\rm ref} = \frac{2\pi/\mathcal{C}_{\mathcal{F},2}}{\lI}\Cl r^{\frac{1\mp 1}{2}} \frac{\ln_{\psi-1}(r)}{\ln_{\psi}(r)}\,.
\end{align}

With these expressions at hand, we can now ask how the peak scales relate to the integral scale in this simple case (cf.~the discussion in Sec.~\ref{sec:CorrLen}). For a single power law the answer is simple, because $k^{a-\beta}P_{B}^{(\beta)} \propto k^{a+\psi-3}$ is itself a power law and therefore peaks at one of the two ends of the spectrum. For the definition (\ref{2piLE}) we get
\begin{align} \label{Lpeaksingle}
&L_{{\rm peak},a} \nn\\
&= 
\begin{cases}
\frac{2\pi/\mathcal{C}_{\mathcal{F},2}}{k_{\rm min}} = \frac{2\pi/\mathcal{C}_{\mathcal{F},2}}{\kappa k_{\rm ref}} = \frac{\lI}{\mathcal{C}_{\lambda}} \frac{\ln_{\psi}(r)}{\ln_{\psi-1}(r)} \,, & a < 3-\psi\,, \\
\frac{2\pi/\mathcal{C}_{\mathcal{F},2}}{k_{\rm max}} = \frac{2\pi/\mathcal{C}_{\mathcal{F},2}}{\kappa r k_{\rm ref}} = \frac{\lI}{\mathcal{C}_{\lambda}} \frac{1}{r} \frac{\ln_{\psi}(r)}{\ln_{\psi-1}(r)}\,, & a > 3-\psi\,, \\
\end{cases}
\end{align}
while it is undefined for $a = 3-\psi$, since $k^{a-\beta}P_{B}^{(\beta)}(k)$ is then constant over the whole range.

In Fig.~\ref{fig:singleExamples} we show how $L_{{\rm peak},a}/\lI$ varies with $r$. For $a<3-\psi$ the ratio increases, while for $a>3-\psi$ we get a decrease. Overall, there are five regimes regarding the asymptotic behavior of $L_{{\rm peak},a}/\lI$, as shown in Tab.~\ref{tab:peaktab}, from which one can see that the larger $r$, the more $L_{{\rm peak},a}$ and $\lI$ tend to differ (even though $\Cl L_{{\rm peak},a}/\lI$ approaches the constant value $(\psi-1)/\psi$ for $\psi < 0$ with $a<3-\psi$ and for $\psi > 1$ with $a > 3-\psi$), such that the statement $L_{{\rm peak},a} \simeq \lI$ is not necessarily true, especially for large $r$. The physical reason is that $\lI$ is an energy-weighted average over all the scales present, whereas $L_{{\rm peak},a}$ is pinned to one end of the spectrum: adding scales moves $\lI$ away from that end. More precisely, the two integrals in Eq.~(\ref{deflambdaI}), $\int k^{\psi-2}\,\dd k$ and $\int k^{\psi-1}\,\dd k$, are dominated by the same end of the spectrum for $\psi < 0$ (namely $k_{\rm min}$) and for $\psi > 1$ ($k_{\rm max}$), in which case $\lI$ is pinned to that end, and $L_{{\rm peak},a}/\lI$ converges if the peak sits at the same end; for $0 < \psi < 1$, however, the former is dominated by $k_{\rm min}$ and the latter by $k_{\rm max}$, so that $\lI$ depends on both ends. Even where the ratio converges, it need not be close to unity: for a Kolmogorov spectrum ($\psi = -2/3$) and $a = 2$, one finds $L_{{\rm peak},2}/\lI \to 5/(2\Cl)$, i.e.~a factor of $10$ for $\Cl = 1/4$.

\begin{table}
    \centering
    \renewcommand{\arraystretch}{1.8}
    \setlength{\tabcolsep}{5pt}

    \caption{Asymptotic behavior of $\frac{L_{{\rm peak},a}}{\lI}/\mathcal{C}_{\lambda}^{-1}$ for large $r$ according to Eq.~(\ref{Lpeaksingle}).}

    \begin{tabular}{@{}c | c | c | c | c | c@{}}
        \toprule
        & $\psi<0$
        & $\psi=0$
        & $0<\psi<1$
        & $\psi=1$
        & $\psi>1$ \\
        \midrule

        $a<3-\psi$
        & $\frac{\psi-1}{\psi}$
        & $\ln(r)$
        & $\left|\frac{\psi-1}{\psi}\right|r^{\psi}$
        & $\frac{r}{\ln(r)}$
        & $\frac{\psi-1}{\psi}r$ \\
        \hline
        
        $a>3-\psi$
        & $\frac{\psi-1}{\psi}\frac{1}{r}$
        & $\frac{\ln(r)}{r}$
        & $\left|\frac{\psi-1}{\psi}\right|r^{\psi-1}$
        & $\frac{1}{\ln(r)}$
        & $\frac{\psi-1}{\psi}$ \\

        \bottomrule
    \end{tabular}

    \label{tab:peaktab}
\end{table}

\subsubsection{Two-Component Continuous Spectrum} \label{sec:continuousS}

For $N=2$, Eq.~(\ref{PBgenkappar}) becomes
\begin{align} 
&P_{B}^{(\beta)}(k)  = \frac{\Brms^{2}}{k_{\rm ref}^{3-\beta}} \nn\\
&\times\left[ A_{1}  \left(\frac{k}{k_{\rm ref}}\right)^{n_{1}^{(\beta)}} \Pi_{k_{\rm ref}\kappa_{1}}^{k_{\rm ref}\kappa_{1}r_{1}}(k) + A_{2}  \left(\frac{k}{k_{\rm ref}}\right)^{n_{2}^{(\beta)}} \Pi_{k_{\rm ref}\kappa_{2}}^{k_{\rm ref}\kappa_{2}r_{2}}(k) \right]\,,
\end{align}
while Eqs.~(\ref{reckappa}) and (\ref{recGen}) simplify to
\begin{align} 
\kappa_{2} &= r_{1} \kappa_{1}\,, \\
\frac{w_{2}}{w_{1}}  &= \frac{\ln_{\psi_{2}}(r_{2})}{\ln_{\psi_{1}}(r_{1})} \left(\frac{\kappa_{2}}{\kappa_{1}}\right)^{\psi_{1}}\,. \label{w2w1N2}
\end{align}
In addition, if we use the grid-based approach, from Eq.~(\ref{gridbased}) we get 
\begin{equation}
\frac{\kappa_{2}r_{2}}{\kappa_{1}} = r_{1} r_{2} = \frac{\mathcal{N}_{\rm grid}}{g}\,.
\end{equation}

Since it is often necessary to rescale simulations, i.e.~to change the number of grid points from $\mathcal{N}_{\rm grid}$ to $\mathcal{N}_{\rm grid}'$, one has to be aware of how the rescaling changes the relevant quantities if $\lI$ and $\Brms^{2}$ are to be kept constant, and choose the convention accordingly.

For example, if we make the convenient choice of setting the reference wavenumber $k_{\rm ref}$ equal to the break wavenumber between the two ranges, i.e.~$k_{\rm ref} = k_{\rm min,2}$ and therefore $\kappa_{2} = 1$, we can select an arbitrary $\kappa\equiv\kappa_{1}$ from the range $g/\mathcal{N}_{\rm grid}<\kappa<1$ and then calculate
\begin{equation} 
r_{1} = \frac{1}{\kappa}\,,\,r_{2} = \kappa \frac{\mathcal{N}_{\rm grid}}{g}\,.
\end{equation}
If we then also choose $w_{2}=1$, Eq.~(\ref{w2w1N2}) becomes
\begin{equation} \label{w1grid}
w_{1} = \kappa^{\psi_{1}}\frac{\ln_{\psi_{1}}\left(\frac{1}{\kappa}\right)}{\ln_{\psi_{2}}\left( \kappa \frac{\mathcal{N}_{\rm grid}}{g} \right)}\,.
\end{equation}
Then, according to Eqs.~(\ref{Aipi}) and (\ref{knorm}), $k_{\rm ref}$ as well as $A_{1}$ and $A_{2}$ may be calculated as
\begin{align}
k_{\rm ref} &= \frac{2\pi/\mathcal{C}_{\mathcal{F},2}}{\lI} \Cl \frac{\kappa^{\psi_{1}-1} \ln_{\psi_{1}-1}\left(\frac{1}{\kappa}\right) + \ln_{\psi_{2}-1}\left(\kappa \frac{\mathcal{N}_{\rm grid}}{g}\right)}{\kappa^{\psi_{1}}\ln_{\psi_{1}}\left( \frac{1}{\kappa} \right) + \ln_{\psi_{2}}\left(\kappa \frac{\mathcal{N}_{\rm grid}}{g}\right)}\,, \label{krefgrid}\\
A_{1} &= A_{2} = \frac{\Crms^{-1}}{\kappa^{\psi_{1}}\ln_{\psi_{1}}\left( \frac{1}{\kappa} \right) + \ln_{\psi_{2}}\left(\kappa \frac{\mathcal{N}_{\rm grid}}{g}\right)} \,, \label{Agrid}
\end{align}
such that the spectrum is fully determined as
\begin{align} \label{PBgrid}
&P_{B}^{(\beta)}(k) = \frac{\Brms^{2}}{k_{\rm ref}^{3-\beta}} \frac{\Crms^{-1}}{\kappa^{\psi_{1}}\ln_{\psi_{1}}\left( \frac{1}{\kappa} \right) + \ln_{\psi_{2}}\left(\kappa \frac{\mathcal{N}_{\rm grid}}{g}\right)} \nn\\
&\times\left[ \left(\frac{k}{k_{\rm ref}}\right)^{n_{1}^{(\beta)}} \Pi_{k_{\rm ref}\kappa}^{k_{\rm ref}}(k) + \left(\frac{k}{k_{\rm ref}}\right)^{n_{2}^{(\beta)}} \Pi_{k_{\rm ref}}^{k_{\rm ref}\kappa \frac{\mathcal{N}_{\rm grid}}{g}}(k) \right]\,.
\end{align}
Using these considerations, a rescaling of the spectrum from $\mathcal{N}_{\rm grid}$ to $\mathcal{N}_{\rm grid}'$ grid points can be achieved through a simple substitution $\mathcal{N}_{\rm grid}\rightarrow\mathcal{N}_{\rm grid}'$, $\kappa\rightarrow \kappa'$ in Eqs.~(\ref{krefgrid}), (\ref{Agrid}), and (\ref{PBgrid}), with $\kappa'$ chosen from the range $g/\mathcal{N}_{\rm grid}'<\kappa'<1$.

\section{Conclusions} \label{sec:Conclusions}

In this work, we first investigated the parametrization of the conventions used for turbulent spectra of general form, before turning to the specific case of power-law spectra. The purpose of these considerations is to establish a universal and unambiguous formalism which may be used when comparing different works and simulations.

The main conclusion from Sec.~\ref{sec:SpectrumDiscussion}
is that in order to clearly identify which convention is being used for the definition of the spectrum and the related quantities, it is strictly necessary to state $\beta$, $\Cl$, $\CP$, $\mathcal{C}_{\mathcal{F},1}$, and $\mathcal{C}_{\mathcal{F},2}$. Only when all these parameters are known can different works be compared with certainty.

Since a mere list of parameter values may itself cause some confusion, we propose that every work states from the beginning which conventions connecting the spectrum with $\Brms^{2}$ and $\lI$ are being used, through three relations:
\begin{align}
B_{i}(\mathbf{x}) &= \frac{1}{\mathcal{C}_{{\rm \mathcal{F}},1}^{3}} \int \tilde{B}_{i}(\mathbf{k}) e^{i \mathcal{C}_{{\rm \mathcal{F}},2} \mathbf{k}\cdot\mathbf{x}}\, {\rm d}^{3}k\,,\\
\left< \tilde{B}_{i}(\mathbf{k}) \tilde{B}_{j}^{*}(\mathbf{k}') \right> &= \CP \left( \delta_{ij} - \hat{k}_{i} \hat{k}_{j} \right) \frac{P_{B}^{(\beta)}(k)}{k^{\beta}} \delta(\mathbf{k} - \mathbf{k}')\,,\\
\lI &= \frac{2\pi}{\mathcal{C}_{\mathcal{F},2}}\Cl \frac{\int k^{1-\beta} P_{B}^{(\beta)}(k) \, {\rm d}k}{\int k^{2-\beta} P_{B}^{(\beta)}(k) {\rm d}k}\,, \label{lambdaIfinal}
\end{align}
which are the definitions of the inverse Fourier transform, the connection between the correlation function and the spectrum, and the definition of the integral scale $\lI$, respectively.

One may also consider including a fourth relation,
\begin{align}
\Brms^{2} = \mathcal{C}_{\rm rms} \int k^{2-\beta} P_{B}^{(\beta)}(k) \, {\rm d}k\,,
\end{align}
which is the connection between the root-mean-square value of the considered quantity and the spectrum. This is not strictly necessary, as the constant $\mathcal{C}_{\rm rms}$ is, according to Eq.~(\ref{BrmsGen}), fully determined by the other parameters through
\begin{equation}
\mathcal{C}_{\rm rms} = \frac{8\pi \CP}{\mathcal{C}_{{\rm \mathcal{F}},1}^{6}}\,,
\end{equation}
However, it may be convenient to have an equation analogous to Eq.~(\ref{lambdaIfinal}), especially since $\mathcal{C}_{\rm rms}$ is the only combination of $\CP$ and $\mathcal{C}_{\mathcal{F},1}$ that matters for $\Brms^{2}$.

Finally, if one makes statements using explicitly a symbol for the spectral index, one also has to specify the corresponding convention, i.e.~whether one uses the $n^{(\beta)}$, $n^{(\beta)*}$, or $\tilde{n}^{(\beta)}$ convention. Again, the clearest way to do so is by providing an expression of the form
\begin{equation}
P_{B}^{(\beta)}(k) \propto k^{...}\,,
\end{equation}
where the $...$ has to be replaced by the corresponding expression, i.e.~$n^{(\beta)}$, $-n^{(\beta)*}$, or $2\tilde{n}^{(\beta)}$ for the three cases discussed above.

In Sec.~\ref{sec:PowerLawParam} we developed a comprehensive algorithm to set up broken power-law spectra with prescribed $\Brms^{2}$ and $\lI$, which can be used directly to generate the initial field for simulations. The use of the generalized $\tilde{q}$-exponential and $\tilde{q}$-logarithmic functions is particularly useful, because it reduces the number of special cases that have to be considered when dealing with power-law spectra, and makes the notation more compact.

We then used these expressions to test the common assumption that a peak scale, i.e.~the scale at which most of the energy is concentrated in any of the versions of Eq.~(\ref{2piLE}), approximately corresponds to the integral scale. Apart from the ambiguity in the definition of the peak scale itself (see~Sec.~\ref{sec:CorrLen}), this assumption is in general not true. Therefore, if one wants to compare two simulation setups or their results, one has to carefully consider whether it is really the peak scale or actually the integral scale which is the relevant characteristic length for the physics problem considered.


We have shown this explicitly for the example of a single power-law spectrum, cf.~Eq.~(\ref{Lpeaksingle}) and the discussion thereafter, but this can be generalized to more spectral components. We conclude that there are specific cases in which the statement $L_{{\rm peak},a} \simeq \lI$ is not true, mainly because the ratio $L_{{\rm peak},a}/\lI$ depends on the dynamic range $r=k_{\rm max}/k_{\rm min}$.
While for $2 \le a \le 3$ this dependence is not very strong for most spectral indices, the variation becomes significant when $\psi$ lies within the range $0 \lesssim \psi \lesssim 1$.

This has important consequences for the interpretation of simulation results. For example, when running the same simulation (for $N=1$) with different grid sizes, one effectively changes $r$, since typically $r \simeq \mathcal{N}_{\rm grid} / 2$, where $\mathcal{N}_{\rm grid}$ is the number of grid points per dimension. Scaling the simulation up from a grid size of, say, $\mathcal{N}_\text{grid} = 256$ to $\mathcal{N}_\text{grid}' = 10,080$ (the resolution of one of the largest MHD simulations to date \cite{Beattie_2025}) increases $r$ by a factor of almost~$40$, such that the ratio $L_{{\rm peak},a} / \lI$ can change significantly. Keeping the integral scale fixed between such simulations then requires a non-linear adjustment of $L_{{\rm peak},a}$. In this work, we provide the exact mathematical tools to determine this adjustment.

We close this work by highlighting its limitations. Our results rest on the hypotheses of statistical homogeneity and isotropy, and they capture effects up to second order: a spectrum fixes $\Brms^{2}$ and $\lI$, but not, for instance, the intermittency of the field, which is often pronounced in real turbulence. Moreover, we have treated wavenumbers as continuous. On a finite grid, the spectrum is sampled by a discrete set of modes, which are few at the smallest wavenumbers. For spectra whose energy resides near $k_\text{box}$, the values of $\Brms^{2}$ and $\lI$ realized in a simulation can therefore differ from the continuum values derived here, and they fluctuate between realizations. We expect that these effects are small whenever the peak of the spectrum lies well inside the grid.


\section*{Acknowledgments}

We thank Jennifer Schober for insightful discussions.
RAB acknowledges financial support from the São Paulo Research Foundation (FAPESP), Brazil, grant 2025/10607-7.

\appendix

\section{Recursive Calculation of $r_{i}$ for a Continuous Spectrum if all $w_{i}$ are known} \label{sec:rAppendix}

Eq.~(\ref{recGen}) may be reformulated into an incremental recursive prescription,
\begin{equation} \label{riplus1}
r_{i+1} = \exp_{\psi_{i+1}}\left[\frac{\ln_{\psi_{i}}(r_{i})}{r_{i}^{\psi_{i}}} \frac{w_{i+1}}{w_{i}}\right] \,.
\end{equation}
Due to the definition of the $\tilde{q}$-exponential (cf.~Eq.~(\ref{qexp})) and the conditions (\ref{krwCond}), this expression is only defined for
\begin{equation}
1 + \psi_{i+1}\frac{\ln_{\psi_{i}}(r_{i})}{r_{i}^{\psi_{i}}} \frac{w_{i+1}}{w_{i}} > 0
\end{equation}
or
\begin{equation} \label{ineqpsiiplus1}
\psi_{i+1}\frac{\ln_{\psi_{i}}(r_{i})}{r_{i}^{\psi_{i}}} > - \frac{w_{i}}{w_{i+1}}
\end{equation}
From this inequality, we now derive the allowed values of $r_{i}$, for which we have to consider different cases:

\paragraph{Case $\psi_{i+1}\geq0$} In this case the inequality (\ref{ineqpsiiplus1}) is always fulfilled: its left-hand side is either zero (for $\psi_{i+1}=0$) or positive (for $\psi_{i+1}>0$), since any $\tilde{q}$-logarithm of a number $r_{i}>1$ is positive, while its right-hand side, $-w_{i}/w_{i+1}$, is always negative. Therefore, in this case no constraint is imposed on $r_{i}$ apart from $r_{i}>1$.

\paragraph{Case $\psi_{i}\leq0$, $\psi_{i+1}<0$} In this case, the inequality (\ref{ineqpsiiplus1}) can be transformed into
\begin{equation} \label{caseb1}
r_{i} < \exp_{-\psi_{i}}\left( - \frac{1}{\psi_{i+1}} \frac{w_{i}}{w_{i+1}} \right)\,
\end{equation}
which is an additional condition, such that, overall, $r_{i}$ has to be chosen from the range
\begin{equation} \label{caseb2}
1 < r_{i} < \exp_{-\psi_{i}}\left( - \frac{1}{\psi_{i+1}} \frac{w_{i}}{w_{i+1}} \right)\,.
\end{equation}

\paragraph{Case $\psi_{i} > 0$, $\psi_{i+1}<0$.} In this case, the inequality (\ref{ineqpsiiplus1}) may be transformed into
\begin{equation} \label{casec}
1 + \frac{\psi_{i}}{\psi_{i+1}} \frac{w_{i}}{w_{i+1}} < \frac{1}{r_{i}^{\psi_{i}}}\,.
\end{equation}
For $\psi_{i}/\psi_{i+1}\leq-w_{i+1}/w_{i}$, this is always true, as then the left-hand side is non-positive, while the right-hand side is always positive. On the other hand, for $\psi_{i}/\psi_{i+1}>-w_{i+1}/w_{i}$, the inequality (\ref{casec}) may be rearranged into (\ref{caseb1}), therefore again resulting in the overall condition (\ref{caseb2}).

To summarize, $r_{i}$ is restricted to 
\begin{equation}
1 < r_{i} < \exp_{-\psi_{i}}\left( - \frac{1}{\psi_{i+1}} \frac{w_{i}}{w_{i+1}} \right)
\end{equation}
for
\begin{equation}
\psi_{i+1} < \min\left\{0,-\frac{w_{i}}{w_{i+1}}\psi_{i} \right\}\,,
\end{equation}
while otherwise we just have the default restriction $r_{i}>1$. This condition reflects the boundedness of the $\tilde{q}$-logarithm for negative $\tilde{q}$: if the next segment decreases steeply ($\psi_{i+1} < 0$), its energy cannot exceed a certain multiple of that of the previous segment, however large its dynamic range.

\end{document}

%% file: figures/overview.tex
\begin{tikzpicture}[
        box/.style = {
                draw,
                rounded corners = 3pt,
                minimum width = 17mm,
                minimum height = 7mm,
                inner sep = 3pt,
                align = center,
                font = \small
            },
        aux/.style = {
                box,
                dashed,
                draw = black!50,
                minimum width = 16mm,
                font = \footnotesize
            },
        op/.style = {
                font = \footnotesize,
                align = center,
                text = black!70
            },
        par/.style = {
                font = \footnotesize,
                align = center
            },
        arr/.style = {
                -{Stealth[length = 5pt]},
                thick,
                draw = black!70
            },
        pair/.style = {
                {Stealth[length = 5pt]}-{Stealth[length = 5pt]},
                thick,
                draw = black!70
            }
    ]

    \node[box] (B) {$\mathbf{B}(\mathbf{x})$};
    \node[box, below = 10mm of B] (Bt) {$\tilde{\mathbf{B}}(\mathbf{k})$};
    \node[box, below = 10mm of Bt] (P) {$P_{B}^{(\beta)}(k)$};
    \node[box, below = 15mm of P, xshift = -26mm] (Brms) {$\Brms^{2}$};
    \node[box, below = 15mm of P, xshift = 26mm] (lam) {$\lI$};

    \draw[pair] (B) --
        node[op, left = 2.5mm] {Fourier\\transform}
        node[par, right = 2.5mm] {$\CF{1}$, $\CF{2}$}
        (Bt);
    \draw[arr] (Bt) --
        node[op, left = 2.5mm] {ensemble\\average}
        node[par, right = 2.5mm] {$\CP$, $\beta$}
        (P);

    \draw[arr] (P.south) --
        node[par, pos = 0.5, above left = 0.5mm and 1mm] {\textcolor{black!70}{$k$-integral}\\$\Crms = 8\pi \CP / \CF{1}^{6}$}
        (Brms.north);
    \draw[arr] (P.south) --
        node[par, pos = 0.5, above right = 0.5mm and 1mm] {\textcolor{black!70}{$k$-integral}\\$\Cl$, $\CF{2}$}
        (lam.north);

\end{tikzpicture}